\documentclass[
aps,
prd,
superscriptaddress,
nofootinbib,
floatfix]
{revtex4}
\usepackage{graphicx,
longtable,
amssymb,%
color,
bm}
\begin{document}
\interfootnotelinepenalty=10000
\setcounter{totalnumber}{1}
\renewcommand{\topfraction}{0.95}\renewcommand{\bottomfraction}{0.95}
\renewcommand{\textfraction}{0.05}\renewcommand{\floatpagefraction}{0.99}
\title{				Global analysis of neutrino oscillations and mass ordering in the light of JUNO}
%
\author{        	Francesco~Capozzi}
\affiliation{   	Dipartimento di Scienze Fisiche e Chimiche, Universit\`a degli Studi dell'Aquila, 67100 L'Aquila, Italy}
\affiliation{		Istituto Nazionale di Fisica Nucleare (INFN), Laboratori Nazionali del Gran Sasso, 67100 Assergi (AQ), Italy}
\author{        	Eligio~Lisi}
\affiliation{   	Istituto Nazionale di Fisica Nucleare, Sezione di Bari, 
               		Via Orabona 4, 70126 Bari, Italy}
\author{        	Francesco~Marcone}
\affiliation{   	Dipartimento Interateneo di Fisica ``Michelangelo Merlin,'' 
               		Via Amendola 173, 70126 Bari, Italy}%
\affiliation{   	Istituto Nazionale di Fisica Nucleare, Sezione di Bari, 
               		Via Orabona 4, 70126 Bari, Italy}
\author{        	Antonio~Marrone}
\affiliation{   	Dipartimento Interateneo di Fisica ``Michelangelo Merlin,'' 
               		Via Amendola 173, 70126 Bari, Italy}%
\affiliation{   	Istituto Nazionale di Fisica Nucleare, Sezione di Bari, 
               		Via Orabona 4, 70126 Bari, Italy}
\begin{abstract}
\medskip
We present a global analysis of solar, atmospheric, accelerator and reactor neutrino oscillation data, 
including new results released in 2026. We assume the standard three-neutrino ($3\nu$) framework, parametrized by three mixing angles 
$(\theta_{12},\theta_{13},\,\theta_{23})$, a Dirac phase $\delta$, and two squared mass differences, $\delta m^2>0$ and 
$\Delta m^2 \gtrless  0 $, where the discrete parameter $\alpha= \mathrm{sign}(\Delta m^2)$ distinguishes normal ordering (NO, $\alpha=+1$) from inverted ordering (IO, $\alpha=-1$) for the neutrino masses. First, we combine solar, short-baseline and long-baseline reactor data, that constrain 
 $(\theta_{12},\delta m^2,\,\theta_{13},\,|\Delta m^2|)$ but not $(\theta_{23},\,\delta,\,\alpha)$.  
Next, we introduce in sequence the constraints from the medium-baseline reactor JUNO, from accelerator searches in flavor disappearance and appearance mode, and from atmospheric neutrino experiments, whose combinations can probe the whole parameter space. Including all data, we find that: 
NO is preferred over IO at $3.9\sigma$; all the \textcolor{black}{oscillation} parameters are constrained at $\pm 3\sigma$ level (at least); there are  
slight hints for $\sin\delta<0$ (at $1.4\sigma$) and $\theta_{23}<\pi/4$ (at $0.3\sigma$). The global $3.9\sigma$ preference for NO is dominated by the 
combination of atmospheric and JUNO datasets: if JUNO (atmospheric) data are excluded from the fit, the preference is lowered to $2.7\sigma$ ($2.0\sigma$), and 
to $1.0\sigma$ if both are excluded. We discuss the interplay of different experiments  
(separately and in combination) in constraining the current $3\nu$ scenario. 
We also highlight a few issues in the oscillation data analysis, 
that require progress in understanding various neutrino interaction processes and experimental systematics.  
\end{abstract}
\maketitle

\vspace{-6mm}
\section{Introduction}
\label{Sec:Intro}
\vspace{0mm}

Neutrino science \textcolor{black}{continues} to be at the frontier of modern particle physics and related fields in nuclear physics, astrophysics and cosmology \cite{ParticleDataGroup:2026mpi}. In this context, neutrino oscillations play a very important role as probes of fundamental lepton properties and
parameters \cite{PDG1}. Within the standard three-neutrino ($3\nu$) framework, oscillations among the neutrino flavor states $\nu_\alpha = (\nu_e,\,\nu_\mu,\,\nu_\tau)$ 
are governed by three mixing angles 
$(\theta_{12},\theta_{13},\,\theta_{23})$, a Dirac phase $\delta$ related to leptonic charge-conjugation--parity (CP) properties, 
and two squared mass differences, $\delta m^2>0$ and 
$\Delta m^2 \gtrless  0 $. The discrete parameter $\alpha= \mathrm{sign}(\Delta m^2)$ distinguishes normal ordering (NO, $\alpha=+1$) from inverted ordering (IO, $\alpha=-1$) for the neutrino masses.

Global analyses of neutrino oscillation data 
\cite{Capozzi:2025wyn,Capozzi:2025ovi,Esteban:2024eli,deSalas:2020pgw} 
represent an effective way to constrain the above parameters, through proper statistical
combinations of likelihood or $\chi^2$ functions derived from solar, reactor, accelerator and atmospheric experiments. 
So far, any such experiment could probe only one leading oscillation frequency at a time (governed by either $\delta m^2$ or $\Delta m^2$).
Recently, observations of two-frequency reactor neutrino oscillations over medium baselines 
in the Jiangmen Underground Neutrino Observatory (JUNO) 
\cite{JUNO:2026tap}
have provided outstanding results, both by themselves and in connection with any 
other neutrino experiment.
Prompted by this and other recent results released in 2026, we present an up-to-date global
analysis of neutrino oscillations, with emphasis on the interplay and complementarity of different datasets, as well as on emerging statistical and
systematic aspects that deserve renewed attention. In particular, we find a global $3.9\sigma$ indication in favor of NO, and discuss its 
``deconstruction'' into different (and not necessarily converging) contributions in the light of JUNO. We also assess in detail the status of the other
(known and unknown) oscillation parameters and their related uncertainties.

Our work builds upon a series of global neutrino data analyses that was started more than thirty years ago 
\cite{Fogli:1993ck}. 
With respect to the latest fits in this series \cite{Capozzi:2025wyn,Capozzi:2025ovi}, we 
consider different sequences of increasingly rich datasets that, in our opinion, are more appropriate to highlight the impact of JUNO
and other recent data on both the discrete parameter $\alpha=\pm1$ and on the continuous mass-mixing parameters. 
Most of the results are shown through tables and figures, with limited accompanying comments. 

This paper is organized as follows.  
In Sec.~\ref{Sec:Rece} we introduce the updated experimental results included in the analysis.
In Sec.~\ref{Sec:Conv} we briefly introduce our conventions and dataset sequences, together \textcolor{black}{with} related physics aspects. 
In Sec.~\ref{Sec:Glob} we present the results of the global analysis of neutrino oscillations, and discuss their deconstruction into different contributions
in the light of JUNO. In particular,
in Sec.~\ref{Sec:Sola} we study the interplay of solar and reactor constraints, while
in Sec.~\ref{Sec:Acce} we study the separate and combined impact of different accelerator and atmospheric constraints.
Finally, in Sec.~\ref{Sec:Summ} we summarize our main findings and highlight some statistical and systematic issues that, in our opinion, deserve particular attention. Numerical $\chi^2$ tables
are separately available at {\tt www.global-nu.org} \cite{globalnu}.

\vspace{0mm}
\section{Recent results included in the analysis}
\label{Sec:Rece}
\vspace{0mm}

Several interesting results have been presented after the analyses in \cite{Capozzi:2025wyn,Capozzi:2025ovi}, 
especially at the {\em Neutrino 2026\/} conference \cite{Nu2026} and in subsequent papers. 
We briefly discuss the updates that are included (or not) in this work, as well as the inputs that remain unchanged. Reactor and accelerator experiments are
characterized by their baseline $L$. 

{\bf Solar neutrinos.} There are no updates about data fits concerning the experiments 
Homestake (Cl) \cite{Cleveland:1998nv},
GALLEX/GNO \cite{GALLEX:1998kcz,Kaether:2010ag,GNO:2005bds} 
and SAGE (Ga) \cite{SAGE:2009eeu}, 
Borexino (BX) \cite{Borexino:2017rsf}, 
Sudbury Neutrino Observatory (SNO)  \cite{SNO:2011hxd}
and Super-Kamiokande I-IV (SKsol) \cite{Super-Kamiokande:2023jbt}. 
We continue to adopt the standard solar model from \cite{SSM} (version MB22m) 
and the Ga cross section from 
\cite{Haxton:2025hye}. 

{\bf Short-baseline reactor (SBrea) neutrinos, $\bm L\sim 1$~km.} There are no changes about data fits concerning 
 the experiments
Daya Bay \cite{DayaBay:2022orm, DBZenodo}, 
RENO \cite{RENO:2024msr}, 
and Double Chooz \cite{DoubleChooz:2019qbj}. 

{\bf Medium-baseline reactor (MBrea) neutrinos, $\bm L\sim 50$~km.} The second JUNO data release and the oscillation analysis for 207.2 live days have been presented in \cite{JUNO:2026tap,JUNO2026}. 
Building upon previous MBrea simulations \cite{Capozzi:2013psa,Capozzi:2015bpa,Capozzi:2020cxm} 
we have developed a dedicated code including current JUNO binned spectra, backgrounds and systematics 
\cite{JUNO:2026tap,JUNOanc} 
that reproduces very well the official $\chi^2$ profiles of ($\delta m^2,\,\pm\Delta m^2,\,\theta_{12}$) 
for constrained $\theta_{13}$, including the series of quasi-degenerate $\pm\Delta m^2$ minima \cite{JUNO:2026tap}. 
However, we leave $\theta_{13}$ free in our analysis. 

{\bf Long-baseline reactor (LBrea) neutrinos, $\bm L\gtrsim 100$~km.} 
The fit to KamLAND (KL) data \cite{KamLAND:2013rgu,KLdata} remains unchanged.
We include the latest Sudbury Neutrino Observatory Plus (SNO+) results from \cite{SNO:2025chx}, using 
directly their $\chi^2$ maps in $(\delta m^2,\,\theta_{12})$ parameters \cite{SNOanc}, 
and neglecting the weak dependence on $\theta_{13}$.
We also include the first results from Super-Kamiokande (SK) reactor neutrino observation 
with gadolinium from \cite{Super-Kamiokande:2026rrv} (SKrea), by
developing a dedicated code that reproduces their $(\delta m^2,\,\theta_{12})$ 
results for constrained $\theta_{13}$; however, we 
leave $\theta_{13}$ free in our analysis. 

{\bf Long-baseline accelerator (Accel) neutrinos, $\bm L \sim O(10^{2-3})$~km.} We have updated our accelerator fit codes to 
account for the latest data and reanalyses presented by the Tokai-to-Kamioka (T2K) \cite{T2K2026,T2K:2026fmj} and by the
NuMI Off-axis $\nu_e$ Appearance (NOvA)  experiment \cite{NOvA2026}. We keep previous constraints from the concluded MINOS
experiment \cite{MINOS:2014rjg} 
(weaker than those from T2K and NOvA). Such constraints appear to be altered 
(with noticeably non-maximal $\theta_{23}$) 
in a recent reanalysis of MINOS data using improved beam and interaction models \cite{MINOS2026}; however, the 
publicly released information is not yet sufficient for independent fits. 

{\bf Atmospheric (Atmos) neutrino experiments.} We continue to use the previous $\chi^2$ maps released by the IceCube (IC) collaboration with null offset between IO and NO \cite{IceCubeCollaboration:2024ssx,ICanc}
and by the Super-Kamiokande (SKatm) collaboration with their nonzero offset \cite{Super-Kamiokande:2023ahc,SKatmanc}.  
We include the weaker constraints from KM3NeT/ORCA (KM3) 6-string data 
\cite{KM3NeT:2024ecf} by using their recent public analysis \cite{KM3anc}.
Updated (preliminary) 
results by IC \cite{IC2026}, SKatm \cite{SKatm2026}, and KM3 \cite{KM32026} indicate some changes in their allowed regions 
and IO-NO offsets. However, the publicly released information is not sufficient to be used in our fits at present. 
  
{\bf Summary of updates.} The main updates in this work concern recent and well-documented results from 
JUNO \cite{JUNO:2026tap,JUNOanc}, SNO+ \cite{SNO:2025chx,SNOanc}, SKrea \cite{Super-Kamiokande:2026rrv}, 
T2K \cite{T2K2026,T2K:2026fmj}, NOvA \cite{NOvA2026}, and KM3 \cite{KM3NeT:2024ecf,KM3anc}. 
Less-documented results from the MINOS reanalysis \cite{MINOS2026} and from preliminary updates 
of IC \cite{IC2026}, SKatm \cite{SKatm2026} and KM3 \cite{KM32026} data are not included. 
All the other oscillation inputs remain unchanged.

\vspace{0mm}
\section{Conventions, sequences of datasets, and related physics aspects}
\label{Sec:Conv}
\vspace{0mm}

As in previous works, we use a $\chi^2$ approach in the analysis of separate and combined datasets. 
For a given set of mass-mixing parameters ${\mathbf{p}}=\{p_i\}$ we adopt the usual metric for the statistical distance from the 
global best fit \cite{PDGstat},
\begin{equation}
N_\sigma({\mathbf{p}}) = \sqrt{\chi^2({\mathbf{p}})-\chi^2_\mathrm{min}}\ .
\label{Nsigma}
\end{equation} 
Projecting the $N_\sigma({\mathbf{p}})$ 
allowed regions onto a single parameter $p_j$, one gets the corresponding $ N_\sigma(p_j)$ interval
around its best fit value. In figures and tables, we shall typically report allowed regions or intervals
for one or more integer values of $N_\sigma$.

The statistical distance between the IO and NO cases is conventionally endowed with a sign,
\begin{equation}
N^\alpha_\sigma = \pm \sqrt{\left|\chi^2_\mathrm{min}(\mathrm{IO})-\chi^2_\mathrm{min}(\mathrm{NO})\right|}\ ,
\label{Nalpha}
\end{equation} 
where $N^\alpha_\sigma>0$ (or $<0$) if NO (or IO) is preferred at best fit.%
\footnote{\textcolor{black}{For readability, values of $\Delta\chi^2$, $N_\sigma$ and $N^\alpha_\sigma$ are rounded to one decimal
digit in the text. For more digits, see the numerical results on the website {\tt www.global-nu.org} \protect\cite{globalnu}.}}

Concerning the continuous oscillation parameters, we adopt the standard notation for 
the neutrino mixing angles $\theta_{ij}$, the CP phase $\delta$ and the indexing of masses $m_i$  
\cite{ParticleDataGroup:2026mpi,PDG1}. Different conventions may be adopted for the squared mass differences 
\cite{Bilenky:2015bvt}. 
Below we discuss our convention and related physics expectations in NO and IO; we also 
explain the logic for specific combinations of data sets and global fit sequences.

\subsection{Squared mass differences: Conventions and mass-ordering effects}

In the $3\nu$ framework, only two among the three squared mass differences $\Delta m^2_{ij}=m^2_i-m^2_j$ are independent, and only two mass
spectra (NO and IO) are physically different. As used in previous works and partly anticipated, we adopt the independent parameters:
\begin{eqnarray}
\label{dm2}
\delta m^2 &=& \textcolor{black}{m^2_2}-m^2_1 >0\ ,\\
\label{Dm2}
\Delta m^2 &=& \frac{1}{2}(\Delta m^2_{31}+\Delta m^2_{32}) \gtrless 0\ ,
\end{eqnarray}
and the associated (discrete) sign parameter
\begin{equation}
\label{alpha}
\alpha=\mathrm{sign}(\Delta m^2) = \pm 1\ ,
\end{equation}
that characterizes the mass spectra for NO ($+1$) and IO ($-1$). We shall report fit results
for $\delta m^2$ and $|\Delta m^2|$ (with $\alpha=\pm1$) in figures and tables. Only in tables, supplementary 
results for $|\Delta m^2_{31}|$ and $|\Delta m^2_{32}|$ will be reported to allow contact with other conventions.

In the context of $\nu_e\to\nu_e$ disappearance in vacuum, one can introduce 
an auxiliary quantity $\Delta m^2_{ee}$  \cite{Parke:2016joa} defined as \cite{deGouvea:2005hk,Nunokawa:2005nx,Minakata:2006gq}:  
\begin{equation}
\Delta m^2_{ee} = |\Delta m^2| + \frac{1}{2}\alpha (\cos^2\theta_{12}-\sin^2\theta_{12})\delta m^2 >0 \ .
\label{Dm2ee}
\end{equation}
This effective parameter helps to understand the different sensitivities to $\Delta m^2$ and $\alpha$ in 
short-, medium- and long-baseline reactor experiments (dubbed as SBrea, MBrea and LBrea
in the previous Section), as summarized below.

SBrea experiments measure (for given input values of $\delta m^2$ and $\theta_{12}$) 
the same $\Delta m^2_{ee}$ value in both NO and IO, 
corresponding to two numerically different values of 
$|\Delta m^2|$:
\begin{eqnarray}
|\Delta m^2|_\mathrm{NO}&=&|\Delta m^2|_\mathrm{IO} - (\cos^2\theta_{12}-\sin^2\theta_{12})\delta m^2\ 
\label{Dm2diff1}\\
&\simeq&|\Delta m^2|_\mathrm{IO} -  2.9\times 10^{-5}\ \mathrm{eV}^2
\label{Dm2diff2}\ \mathrm{(SBrea)}\ ,
\end{eqnarray}
that are statistically degenerate ($N^\alpha_\sigma=0$). This shift is relatively small, being about one half of
the Daya Bay $1\sigma$ measurement error of $\Delta m^2$ \cite{DayaBay:2022orm}.

On the other hand, MBrea experiments measure generally different $\Delta m^2_{ee}$ values in NO and IO, 
due to an extra modulation phase 
$\varphi>0$ \cite{Minakata:2007tn}, that embeds the beating effects between the two close oscillation frequencies related to $\Delta m^2_{31}$ and $\Delta m^2_{32}$ \cite{Parke:2016joa}. 
At a given neutrino energy $E$, 
the fast-oscillating phase $\Delta_{ee}=\Delta m^2_{ee}L/4E$ gets an extra contribution \cite{Minakata:2007tn}
\begin{equation}
\Delta_{ee}\to \Delta_{ee} + \frac{1}{2}\alpha \varphi(\delta m^2,\,\theta_{12},\,L,\,E)\ ,
\label{Dm2eediff}
\end{equation}
corresponding to two different values of $\Delta m^2_{ee}$ in NO and IO, 
\begin{eqnarray}
\Delta m^2_{ee}|_\mathrm{NO} &\simeq & \Delta m^2_{ee}|_\mathrm{IO} - \langle \varphi\cdot  4E/L \rangle
\label{Dm2eediff1} \\ 
&\simeq& \Delta m^2_{ee}|_\mathrm{IO} - 2.5\times 10^{-5}\ \mathrm{eV}^2\ \mathrm{(JUNO)}
\label{Dm2eediff2}\ ,
\end{eqnarray}
where the brackets $\langle\dots\rangle$ refer to the average over the reactor energy spectrum, 
that we evaluate from numerical estimates \cite{Capozzi:2013psa,Capozzi:2015bpa}. 
The size of the shift in Eq.~(\ref{Dm2eediff2}) is accidentally comparable to the one in Eq.~(\textcolor{black}{\ref{Dm2diff2}}); 
however, while the latter is due to a convention ($\Delta m^2_{ee}$ conversion into $|\Delta m^2|$) implying $N^\alpha_\sigma=0$, 
the former is due to physics ($\varphi$ beating effect), leading to $N_\sigma^\alpha\neq 0$. 
 
From Eqs.~(\ref{Dm2diff1})--(\ref{Dm2eediff2}), the shift
between the best-fit values of $|\Delta m^2|$ expected in JUNO reads:  
\begin{equation}
|\Delta m^2|_\mathrm{NO} \simeq |\Delta m^2|_\mathrm{IO} - 5.4\times 10^{-5}\ \mathrm{eV}^2\ \mathrm{(JUNO)}\ ,
\label{Dm2JUNO}  
\end{equation}
corresponding to a fractional shift of $\sim 2.2\%$, a factor $>2$ larger than the $1\sigma$ error on 
$|\Delta m^2|$ in JUNO \cite{JUNO:2026tap}. 

In general, since \textcolor{black}{JUNO's own} measurements of $(\delta m^2,\,\theta_{12},\,|\Delta m^2|,\,\theta_{13})$ 
are derived by fitting the same energy spectrum, all of them---and not just $|\Delta m^2|$---may numerically change with $\alpha=\pm1$. 
In particular, the $(\delta m^2,\,\theta_{12})$ best-fit values in JUNO are slightly sensitive to mass ordering 
\cite{Capozzi:2013psa}. We \textcolor{black}{recall} that such parameters are also affected by matter effects  
\cite{Capozzi:2013psa,Li:2016txk,Khan:2019doq},
that are instead negligible for $|\Delta m^2|$-driven oscillations in JUNO.

Concerning LBrea experiments, they operate in the regime $\Delta_{ee}\gg 1$, where $\Delta m^2$-driven \textcolor{black}{oscillations} are averaged out. Thus they probe only the $(\delta m^2,\,\theta_{12},\,\theta_{13})$ parameters.

We now consider the expectations for $|\Delta m^2|$ in NO and IO at accelerator and atmospheric experiments. These experiments probe 
$|\Delta m^2|$ mainly through the $\nu_\mu\to\nu_\mu$ disappearance channel. In vacuum, analogously to $\Delta m^2_{ee}$, one may then 
define an effective parameter $\Delta m^2_{\mu\mu}>0$ \cite{deGouvea:2005hk,Nunokawa:2005nx,Minakata:2006gq,Blennow:2013vta}. 
This quantity satisfies a mass-ordering inequality 
opposite to $\Delta m^2_{ee}$, namely, $\Delta m^2_{\mu\mu}|_\mathrm{NO} > \Delta m^2_{\mu\mu}|_\mathrm{IO}$.
While the shift of $\Delta m^2_{\mu\mu}$ (and correspondingly of $|\Delta m^2|$) from NO to IO is robust, its numerical
value is somewhat uncertain, as it depends in part on $\cos \delta$ (unknown) and on $\theta_{23}$ (not accurately known yet).
Moreover, the effective $\Delta m^2_{\mu\mu}$ parameter does \textcolor{black}{not} apply to matter-affected and flavor appearance 
oscillations, that also play a role in both accelerator and atmospheric neutrino phenomenology. Therefore, one should
\textcolor{black}{not} expect precise \textcolor{black}{estimates} for the related $|\Delta m^2|$ shifts from NO to IO.

As a rule of thumb, we find that typical shifts in experiments probing $\nu_\mu$ disappearance roughly amount to:
\begin{equation}
|\Delta m^2|_\mathrm{NO} \approx |\Delta m^2|_\mathrm{IO} + 2.4\times 10^{-5}\textcolor{black}{\,}\mathrm{eV}^2\ \mathrm{(Atmos.,\ Accel.)}\ ,
\label{Dm2A}
\end{equation} 
give or take about $\pm 0.8\times 10^{-5}\textcolor{black}{\,}\mathrm{eV}^2$ to cover parametric and experimental variations.
The shift is in the same ballpark \textcolor{black}{as} Eqs.~(\ref{Dm2diff2}) and~(\ref{Dm2JUNO}), but with opposite sign;
see also \cite{Parke:2024xre,Cerrone:2026clj} 
for other recent numerical estimates of such shifts (in different notations). 
Note that Eq.~(\ref{Dm2A}) corresponds to a percent-level variation, smaller than the current
$|\Delta m^2|$ error quoted by any single accelerator or atmospheric experiment.
The shift in Eq.~(\ref{Dm2A}) is thus expected to emerge more clearly in the combination of $\geq 2$ experiments
probing $\nu_\mu\to\nu_\mu$, than in a single one (where it may be blurred by larger uncertainties). 
Note also that each accelerator or atmospheric experiment 
has its own intrinsic sensitivity to $\alpha=\pm1$, independent of any $|\Delta m^2|$ comparison
with other experiments.

In conclusion, each dataset sensitive to $|\Delta m^2|$ probes its own 
$\chi^2$ difference for $\alpha=\pm1$ ($N^\alpha_\sigma\neq 0$), except for SBrea experiments where $N^\alpha_\sigma= 0$. 
Moreover, the comparison of $|\Delta m^2|$ values in $\geq 2$ datasets helps 
the mass-ordering discrimination, especially by swapping the $\alpha=\pm1$ shifts in opposite directions 
in the channels $\nu_e\to\nu_e$ [see Eqs.~(\ref{Dm2diff2}) and~(\ref{Dm2JUNO})] and
$\nu_\mu\to\nu_\mu$ [see Eq.~(\ref{Dm2A})]. This synergic effect, already emerging in pre-JUNO data analyses, 
is currently most effective in comparison
with JUNO, whose $|\Delta m^2|$ shift from NO to IO is definitely larger than its own $|\Delta m^2|$ uncertainty. 
We remark that we do not use the above $|\Delta m^2|$ shifts as inputs, 
but only as tools to interpret some data fit outputs via $|\Delta m^2|$ (mis)alignments. 
In general, one should check (across various datasets) the alignment of {\em all\/} the parameters,
since one may be shifted at the expense of another in the global fit.

\subsection{The logic of increasing combinations of datasets}

In previous oscillation analyses (from \cite{Capozzi:2013csa} onward) we 
adopted the following methodology: The analysis started with the combination of Solar+\textcolor{black}{LBrea}+Accel data, 
providing a minimal dataset sensitive to all the oscillation parameters; then the fit included SBrea data, 
affecting $\theta_{13}$ directly and other parameters via correlations; 
in the last step, the fit included Atmos data. The latter are phenomenologically rich, but not immediate to interpret,
since they involve neutrino and antineutrino appearance and disappearance 
in vacuum and in matter. The initial JUNO data released in  \cite{JUNO:2025gmd}
probed only $(\delta m^2,\,\theta_{12})$ and could be simply included in the first step of this approach \cite{Capozzi:2025ovi}.
However, the recent JUNO data probe also  $(|\Delta m^2|,\,\theta_{13},\,\alpha)$ and 
can thus affect the combination with any other dataset, requiring a different logic
for progressive sequences of datasets.

The approach adopted in the official JUNO data analysis \cite{JUNO:2026tap} includes first
an external constraint on $\theta_{13}$ from the SBrea experiment Daya Bay \cite{DayaBay:2022orm}, and then 
external constraints on $\Delta m^2$, first from Daya Bay \cite{DayaBay:2022orm} (to lift degenerate JUNO solutions) and then
from Accel data (for a synergic test of NO vs IO). This is equivalent to \textcolor{black}{selecting}
only the dominant results from the JUNO+SBrea+Accel combination, leaving out 
subdominant ones such as: the negative correlation between $(\theta_{13},\,\Delta m^2)$ 
in Daya Bay; the RENO and Double Chooz results; and the \textcolor{black}{Accel constraints themselves} on $\theta_{13}$. 
Similarly, all experiments that measure $\Delta m^2$ (with the only exception of JUNO) 
typically use external constraints for $(\theta_{12},\,\delta m^2)$ from Solar+LBrea data
that, in turn, provide subleading information on $\theta_{13}$. The repeated use of selected
external constraints (as a substitute for full data fits) can capture leading effects,
but remains phenomenologically incomplete, as 
the neglected subleading constraints may provide useful pieces of information. 
 
In this paper we analyze all the available experimental constraints, by constructing 
progressive combinations of datasets, whose sensitivities cover initially a few parameters
and eventually all of them. Correspondingly, the fit sequences provide increasingly accurate 
measurements of the known oscillation parameters, and progressive constraints on the unknown ones.
In Table~\ref{tab:sensitivity} we report the sensitivity of various datasets 
to each oscillation parameter, as well as our default fit sequence, together with associated acronyms. 
In this context, being ``sensitive'' to a parameter $p$ means ``able to measure $p$'' (at least in principle),
while ``weakly sensitive'' means ``in need of an input'' for $p$.  
We now discuss the logic behind the default fit sequence.

As mentioned, the analysis of JUNO, Atmos and Accel data benefits from the measurement of $\theta_{13}$ in SBrea.
In turn, the analysis of SBrea  data (as well as of Accel and Atmos) requires an 
input on $(\theta_{12},\,\delta m^2)$ from either JUNO or Solar+\textcolor{black}{LBrea} data.
In the first step of our default analysis we then consider solar and reactor data (except JUNO) in the combination dubbed SolRea  
(=~Solar+LBrea+SBrea): this is the largest combination with degenerate results in NO and IO. In particular, SolRea data measure 
 $(\theta_{12},\,\delta m^2,\,\theta_{13},\,|\Delta m^2|)$
with no sensitivity to $\alpha$ ($N_\sigma^\alpha=0$). The only effect of $\alpha=\pm 1$ is to translate 
the estimate of $\Delta m^2_{ee}$ by SBrea data into two estimates of $|\Delta m^2|$, one
\textcolor{black}{for} NO and the other for IO [Eq.~(\ref{Dm2diff2})], that are statistically degenerate ($N_\sigma^\alpha$=0).
As a second step, we consider the combination SolRea+JUNO, that 
improves the accuracy of the $(\theta_{12},\,\delta m^2,\,|\Delta m^2|)$ and starts to show (slight) hints of $N_\sigma^\alpha\neq 0$.
As a further step, we combine SolRea+JUNO with Accel data, that in addition probe $(\theta_{23},\,\delta)$ and   
improve the sensitivity to $\alpha=\pm 1$, both intrinsically and in combination with JUNO. 
We also split Accel data into flavor \textcolor{black}{disappearance} (ACdis, sensitive only to $\cos\delta$) and appearance (ACapp, sensitive also to $\sin\delta$)\footnote{\textcolor{black}{ACdis data depend on $\delta$ only through $\cos\delta$, and leave the sign of $\sin\delta$ undetermined ($\delta\leftrightarrow 2\pi-\delta$); ACapp data are also sensitive to the CP-odd term $\propto\sin\delta$, which fixes its sign.}},
leading to the third and fourth \textcolor{black}{steps} in the fit sequence.   
As a fifth and last step, we add atmospheric neutrino data, that improve the constraints
on $(\theta_{23},\,\delta)$ and  on $\alpha$ (via matter effects) in the global analysis (ALL data).

We also consider alternative fit sequences, where the initial and final combinations (SolRea and ALL data, respectively) are kept,
but the intermediate datasets (JUNO, Accel, Atmos) are swapped. Such variants highlight, among
other things, the synergy of JUNO plus either Accel
or Atmos data, and the overall impact of JUNO on rest-of-the-world data (ALL$-$JUNO).
In the following Section we shall present the complete results in the default sequence, and the mass-ordering results in
alternative ones.

\newcommand{\sens}{$\blacksquare$}
\newcommand{\insens}{\rule[0.55ex]{0.7em}{0.5pt}}
\newcommand{\weak}{$\blacktriangledown$}
\begin{table}[t] 
\centering
\resizebox{0.86\textwidth}{!}
{\begin{minipage}{\textwidth}
\caption{\label{tab:sensitivity}
Sensitivities of  datasets to each oscillation parameter:
\sens\ sensitive; \weak\ weakly sensitive; \insens\ insensitive. The second column reports our adopted acronyms.
The last five rows refer to progressive combinations of data in our default fit sequence. }
\begin{ruledtabular}
\begin{tabular}{lccccccccl}
Dataset & Acronym & $\sin^2\theta_{12}$ & $\delta m^2$ & $\sin^2\theta_{13}$ & $|\Delta m^2|$ & $\alpha$ &
$\sin^2\theta_{23}$ & $\delta$ & Comments \\
\hline
Solar 						& Solar & \sens & \sens & \sens & \insens & \insens & \insens & \insens & $|\Delta m^2|$ averaged away \\
Long-baseline reactor 		& LBrea & \sens & \sens & \sens & \insens & \insens & \insens & \insens & $|\Delta m^2|$ averaged away \\
Short-baseline reactor		& SBrea & \weak & \weak & \sens & \sens   & \insens & \insens & \insens & Degenerate $|\Delta m^2|$ best fits for $\alpha=\pm1$ \\
Medium-baseline reactor		& JUNO\footnotemark  & \sens & \sens & \sens & \sens   & \sens   & \insens & \insens & Nondeg.~$|\Delta m^2|$ best fits for $\alpha=\pm1$ \\
Accelerator, \textcolor{black}{disappearance} 	& ACdis & \weak & \weak & \sens & \sens   & \sens   & \sens   & \sens   & Sensitive to $\cos\delta$ only\\
Accelerator, \textcolor{black}{appearance} 		& ACapp & \weak & \weak & \sens & \sens   & \sens   & \sens   & \sens   & Sensitive to both $\cos\delta$ and $\sin\delta$ \\
Accelerator, app.\ + disapp. & Accel & \weak & \weak & \sens & \sens   & \sens   & \sens   & \sens   & Sensitive to $\delta$ (Accel = ACdis+ACapp)\\
Atmospheric					& Atmos & \weak & \weak & \sens & \sens   & \sens   & \sens   & \sens   & Sensitive to $\delta$ (app/dis not separable)\\
\hline
Solar+LBrea+SBrea    	& SolRea& \sens & \sens & \sens & \sens   & \insens & \insens & \insens & 1st step of fit sequences\footnotemark\\
SolRea+JUNO           & & \sens & \sens & \sens & \sens   & \sens & \insens & \insens & 2nd step  (default) \\ 
SolRea+JUNO+ACdis &  & \sens & \sens & \sens & \sens   & \sens   & \sens   & \sens   & 3rd step (default), sensitive to $\cos\delta$\\
SolRea+JUNO+ACdis+ACapp &  & \sens & \sens & \sens & \sens   & \sens   & \sens   & \sens   & 4th step (default), sensitive to $\delta$\\
SolRea+JUNO+Accel+Atmos & ALL & \sens & \sens & \sens & \sens   & \sens   & \sens   & \sens   & 5th step of fit sequences (all data)\\
\end{tabular}
\end{ruledtabular}
\footnotetext[1]{The label ``JUNO standalone'' is also used for fits to JUNO data alone, without combinations with (or input from) other data.}
\footnotetext[2]{Besides the default sequence SolRea/+JUNO/+Accel/+Atmos, other useful sequences involve permutations of the last three addenda. }
\end{minipage}}
\end{table}

\vspace{-2mm}
\section{Global analysis of neutrino oscillation data}
\label{Sec:Glob}
\vspace{-1mm}

\begin{figure}[t]
\begin{minipage}[c]{.98\textwidth}
\includegraphics[width=.98\textwidth,
keepaspectratio]{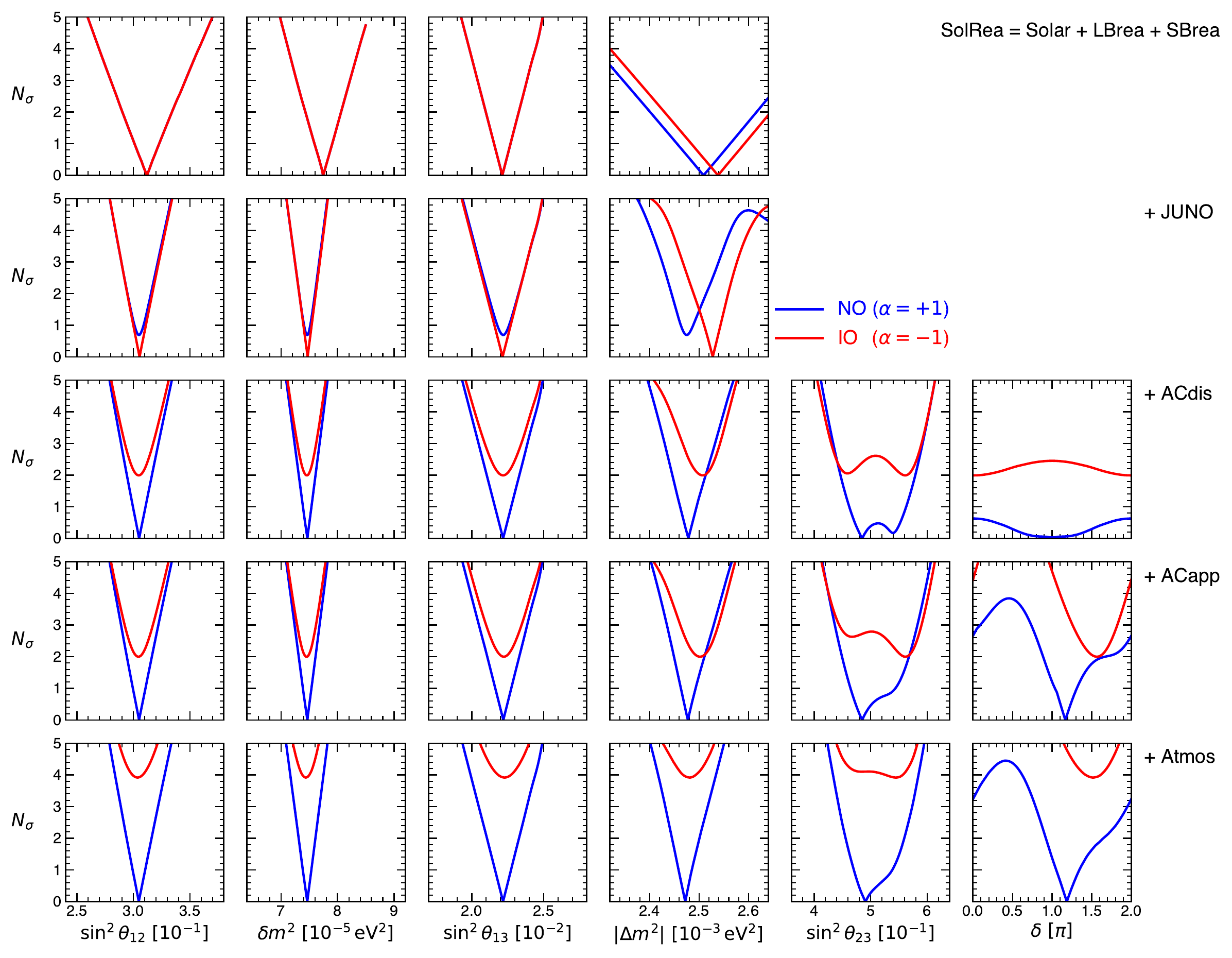}
\vspace*{0mm}
\caption{
\label{Fig_01}
\footnotesize Progressive constraints on $3\nu$ oscillation parameters for our default fit sequence,
in terms of $N_\sigma =\sqrt{\Delta \chi^2}$. 
Blue curves (NO, $\alpha=+1$) and red curves (IO, $\alpha=-1$) are separated by a relative offset $N_\sigma^\alpha$. 
From the top row to the bottom row of panels, the data combinations correspond to: 
$i$) solar, long-baseline and short-baseline reactor data (SolRea), $N_\sigma^\alpha=0.0$; 
$ii$) plus medium-baseline reactor data (+JUNO), $N_\sigma^\alpha=-0.7$; 
$iii$) plus accelerator data in disappearance  (+ACdis), $N_\sigma^\alpha=2.0$;
$iv$) plus accelerator data in appearance  (+ACapp), $N_\sigma^\alpha=2.0$;
$v$) plus atmospheric data (+Atmos), $N_\sigma^\alpha=3.9$ (ALL data).}
\end{minipage}
\end{figure}

In Fig.~\ref{Fig_01}, the five steps of the default fit sequence (see Table~\ref{tab:sensitivity}) are shown, from top to bottom,
through five rows of panels. A column of panels corresponds to a continuous oscillation parameter $p$. In any panel,
the red and \textcolor{black}{black} lines refer to the $N_\sigma(p)$ curves for IO and NO, respectively, vertically separated 
by the offset $N_\sigma^\alpha$ [Eq.~(\ref{Nalpha})].

In the first row of panels (SolRea data fit) the constraints for $\theta_{12}$, $\delta m^2$ and $\theta_{13}$ are degenerate in NO and IO
(up to tiny effects \cite{Fogli:2001wi} that can be neglected at present);
the constraints for $|\Delta m^2|$ are numerically shifted from NO to IO but remain statistically degenerate, consistently with Eq.~(\ref{Dm2diff1}). 
SolRea represents the largest dataset with $N_\sigma^\alpha=0.0$.

The second row of panels includes JUNO data. The central values of $\theta_{12}$ and $\delta m^2$ are lowered,
and their errors are significantly reduced; these changes are 
discussed in the next Section, together with the slight preference for IO ($N_\sigma^\alpha=-0.7$). 
The relative shift between the best-fit values of $|\Delta m^2|$ in NO and IO increases, according to Eq.~(\ref{Dm2JUNO}).

In the third row of panels, ACdis data are included. The $|\Delta m^2|$ best fit is 
almost unchanged in NO, while it is lowered in the IO case;
the latter is also disfavored at $N_\sigma^\alpha=2.0$. These facts signal that the $|\Delta m^2|$ values measured by JUNO and by ACdis 
data are more consistent in NO than in IO. ACdis data introduce a strong sensitivity to $\sin^2 2\theta_{23}$, leading
to two quasi-degenerate best-fit values for $\sin^2\theta_{23}$ in
NO and in IO. ACdis data also introduce a weak sensitivity ($N_\sigma<1$) 
to the CP-conserving part of the oscillation probabilities, modulated by $\cos\delta$. This factor%
\footnote{In standard notation 
\protect\cite{ParticleDataGroup:2026mpi,PDG1}, the CP-conserving factor $\cos\delta$ conventionally appears in
$\nu_\mu\to\nu_\mu$ (but not in $\nu_e\to\nu_e$) oscillation probabilities.  
A convention-independent approach \cite{Denton:2023qmd} shows that the physical sensitivity
to $\cos\delta$ actually emerges from the combination of two disappearance channels,
such as $\nu_\mu\to\nu_\mu$ (ACdis) and $\nu_e\to\nu_e$ (SBrea or JUNO). 
Note that, in any fit sequence considered herein, Accel data are combined 
with $\nu_e\to\nu_e$ data from JUNO or SBrea experiments. }
  makes the $N_\sigma(\delta)$ curves symmetric around $\delta=\pi$.  Note that
current ACdis data slightly prefer $\cos\delta=-1$ in NO and $\cos\delta = +1$ in IO.%
\footnote{For older phenomenological results on the CP-conserving cases $\cos\delta=\pm1$, 
in connection with early indications for $\theta_{13}>0$, see \protect\cite{Fogli:2012ua}.}

In the fourth row of panels, the inclusion of ACapp data lifts the degeneracy of the two solutions in $\theta_{23}$, and introduces
a significant dependence on $\sin\delta$ (in addition to $\cos\delta$), 
without noticeably altering the statistical separation between IO and NO $(N_\sigma^\alpha=2.0)$.
In NO, there is a slight preference for $\theta_{23}$ in the first octant and for CP violation with $\sin \delta<0$. In IO, the latter 
indication becomes stronger, while the preference \textcolor{black}{for} the $\theta_{23}$ octant is flipped.

\begin{table}[t!]
\centering
\resizebox{\textwidth}{!}
{\begin{minipage}{\textwidth}
\caption{\label{tab:globalfit}
Global $3\nu$ oscillation analysis: best-fit values and allowed ranges at 
$N_\sigma = 1$, 2, 3, for either NO or IO. The offset between
IO and NO amounts to $N^\alpha_\sigma=3.9$.
The column labeled ``$1\sigma$'' shows the formal $1\sigma$  accuracy, defined as 1/6 of the 
$\pm 3\sigma$ range, divided by the best-fit value (in percent).
We recall that  $\delta/\pi$ is cyclic (mod 2)
and that $|\Delta m^2| =|\Delta m^2_{31}+\Delta m^2_{32}|/2$. 
We also report supplementary (derived) results for the parameters $|\Delta m^2_{31}|$
and $|\Delta m^2_{32}|$ used in other conventions.
}
\begin{ruledtabular}
\begin{tabular}{c|ccccc|ccccc}
 & \multicolumn{5}{c|}{NO $(\alpha=+1)$} & \multicolumn{5}{c}{IO $(\alpha=-1)$} \\
Parameter & best fit & $1\sigma$ & $2\sigma$ & $3\sigma$ & ``$1\sigma$'' & best fit & $1\sigma$ & $2\sigma$ & $3\sigma$ & ``$1\sigma$'' \\
\hline
$\delta m^2/10^{-5}\,\mathrm{eV}^2$ & 7.465 & 7.386--7.538 & 7.312--7.609 & 7.239--7.681 & 1.0\% & 7.439 & 7.364--7.516 & 7.292--7.589 & 7.218--7.662 & 1.0\% \\
$|\Delta m^2|/10^{-3}\,\mathrm{eV}^2$ & 2.472 & 2.459--2.485 & 2.445--2.501 & 2.432--2.517 & 0.6\% & 2.481 & 2.465--2.497 & 2.449--2.513 & 2.429--2.529 & 0.7\% \\
$\sin^2\theta_{12}/10^{-1}$ & 3.047 & 2.993--3.104 & 2.940--3.160 & 2.888--3.217 & 1.8\% & 3.036 & 2.981--3.092 & 2.928--3.150 & 2.876--3.208 & 1.8\% \\
$\sin^2\theta_{13}/10^{-2}$ & 2.218 & 2.162--2.273 & 2.106--2.328 & 2.049--2.384 & 2.5\% & 2.228 & 2.173--2.283 & 2.118--2.338 & 2.063--2.393 & 2.5\% \\
$\sin^2\theta_{23}/10^{-1}$ & 4.908 & 4.703--5.383 & 4.557--5.594 & 4.439--5.735 & 4.4\% & 5.446 & 5.188--5.592 & 4.546--5.716 & 4.408--5.819 & 4.3\% \\
$\delta/\pi$ & 1.186 & 1.052--1.343 & 0.920--1.647 & 0.790--1.951 & 16.3\% & 1.517 & 1.399--1.632 & 1.277--1.737 & 1.157--1.838 & 7.5\% \\
\hline
$|\Delta m^2_{31}|/10^{-3}\,\mathrm{eV}^2$ & 2.509 & 2.496--2.523 & 2.483--2.538 & 2.469--2.555 & 0.6\% & 2.444 & 2.428--2.459 & 2.412--2.476 & 2.392--2.492 & 0.7\% \\
$|\Delta m^2_{32}|/10^{-3}\,\mathrm{eV}^2$ & 2.435 & 2.421--2.448 & 2.408--2.463 & 2.394--2.480 & 0.6\% & 2.518 & 2.502--2.534 & 2.486--2.551 & 2.466--2.567 & 0.7\% \\
\end{tabular}
\end{ruledtabular}
\end{minipage}}
\end{table}

\begin{table}[b!] 
\centering
\resizebox{\textwidth}{!}
{\begin{minipage}{\textwidth}
\caption{\label{tab:sequences}
\footnotesize
Sequence of steps in data fits (with associated $N^\alpha_\sigma$ between IO and NO). Besides
our default sequence (first pair of columns), three alternative ones are considered
(next three pairs of columns). All of them start with the common
dataset SolRea=Solar+LBrea+SBrea ($N_\sigma^\alpha=0.0$) and end with a fit to ALL data ($N_\sigma^\alpha=+3.9$). 
Accel data are split into ACdis and ACapp.
At intermediate steps, one obtains interesting results for ALL$-$Atmos ($\textcolor{black}{N^\alpha_\sigma}=+2.0$), 
ALL$-$Accel $(\textcolor{black}{N^\alpha_\sigma}=\textcolor{black}{+}3.7)$ and ALL$-$JUNO $(\textcolor{black}{N^\alpha_\sigma}=+2.7)$.}
\begin{ruledtabular}
\begin{tabular}{lr|lr|lr|lr}
 Sequence 1 & $N_\sigma^\alpha$ & Sequence 2 & $N_\sigma^\alpha$ & Sequence 3 & $N_\sigma^\alpha$ & Sequence 4 & $N_\sigma^\alpha$ \\
\hline
 SolRea     & $0.0$ & SolRea & $0.0$ & SolRea & $0.0$ & SolRea & $0.0$ \\
 $+$\,JUNO  & $-0.7$ & $+$\,JUNO & $-0.7$ & $+$\,ACdis & $+1.4$ & $+$\,Atmos & $+3.0$ \\
 $+$\,ACdis & $+2.0$ & $+$\,Atmos & $+3.7$ & $+$\,ACapp & $+1.0$ & $+$\,ACdis & $+3.0$ \\
 $+$\,ACapp & $+2.0$ & $+$\,ACdis & $+4.1$ & $+$\,Atmos & $+2.7$ & $+$\,ACapp & $+2.7$ \\
 $+$\,Atmos & $+3.9$ & $+$\,ACapp & $+3.9$ & $+$\,JUNO & $+3.9$ & $+$\,JUNO & $+3.9$ \\
\end{tabular}
\end{ruledtabular}
\end{minipage}}
\end{table}

Finally, in the fifth row of panels, the inclusion of Atmos data strengthens the constraints on $\theta_{23}$ and $\delta$,
with minor changes in their best-fit values in NO and IO. The statistical rejection of the
IO case reaches the level of $\textcolor{black}{N^\alpha_\sigma}=3.9$. The five bottom panels in Fig.~\ref{Fig_01} represent
a graphical summary of our updated neutrino oscillation data
analysis. The corresponding numerical summary is given in Table~\ref{tab:globalfit}.

\begin{figure}[t]
\begin{minipage}[c]{\textwidth}
\includegraphics[width=\textwidth,
keepaspectratio]{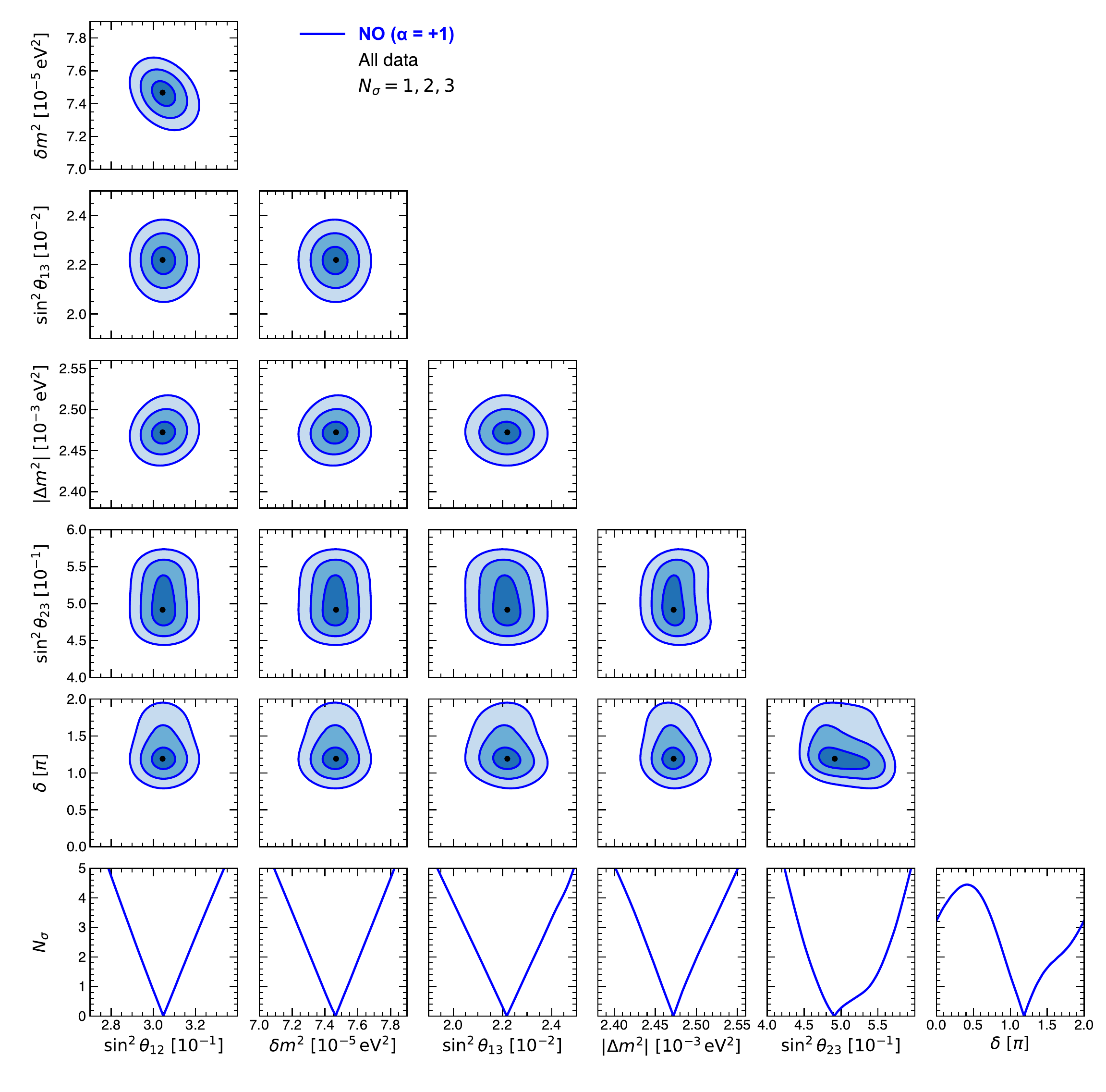}
\vspace*{-7mm} 
\caption{\label{Fig_02}
\footnotesize  Global fit results for parameter covariances in NO. For each pair of oscillation parameters, the shaded regions
are allowed at $N_\sigma = 1,$ 2, 3 around the best fit.
For single parameters, the bottom panels show the projected $N_\sigma$ constraints, corresponding to
the  bottom panels of Fig.~\ref{Fig_01} (NO, blue curves).
} \end{minipage}
\end{figure}

\begin{figure}[t]
\begin{minipage}[c]{\textwidth}
\includegraphics[width=\textwidth,
keepaspectratio]{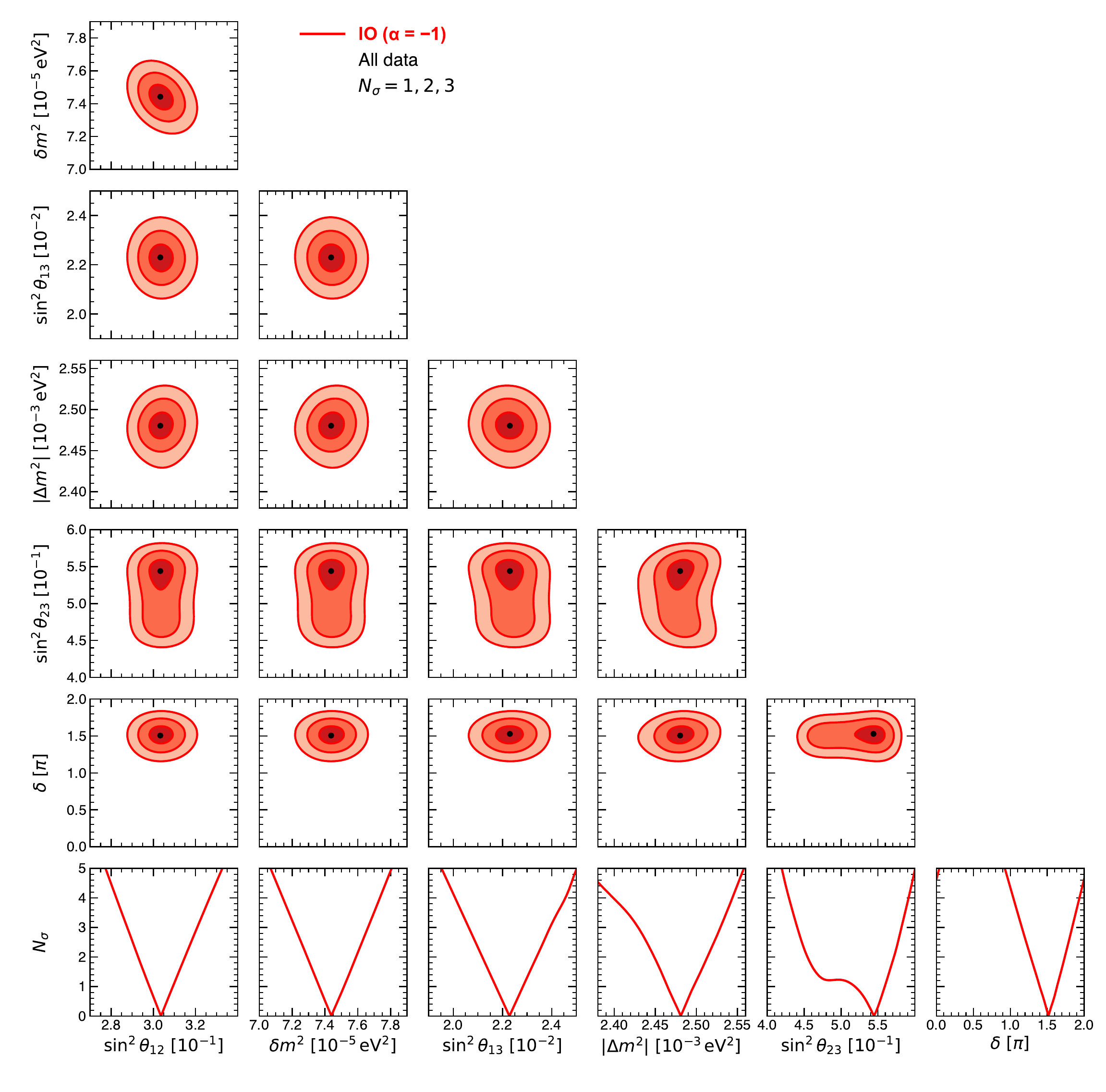}
\vspace*{-7mm}
\caption{\label{Fig_03}
\footnotesize As in Fig.~\ref{Fig_02}, but for the IO case. For single parameters, the bottom panels show the projected $N_\sigma$ constraints, 
corresponding to the bottom panels of Fig.~\ref{Fig_01} (IO, red curves) without the offset $N^\alpha_\sigma=3.9$.  
} \end{minipage}
\end{figure}

Figures~\ref{Fig_02} and~\ref{Fig_03} complete our global fit results, by showing the covariances between any pair of parameters in NO
and IO, respectively. 
Slight correlations appear for the pairs $(|\Delta m^2|,\,\delta m^2)$
and $(|\Delta m^2|,\,\theta_{12})$ in both NO and IO; they imply 
a cross-talk between fits to $\delta m^2$- and $|\Delta m^2|$-driven oscillations (not surprising, since JUNO observes both). 
The covariances are significantly asymmetric for pairs involving $\theta_{23}$ and $\delta$.
For NO, there is also a slight negative correlation in 
$(\delta,\,\sin^2 \theta_{23})$, implying a cross-talk among the unknown parameters (mass ordering, CP phase, $\theta_{23}$ octant): 
to some extent, the uncertainty on one of them can be traded for a shift on another one in the fit.

We now discuss alternative fit sequences.
Table~\ref{tab:sequences} reports four sequences with their $N_\sigma^\alpha$ value
at each step, all starting with SolRea data ($N_\sigma^\alpha=0$)
and ending up with all data ($N_\sigma^\alpha=3.9$). From left to right, the four cases refer to: 
$1)$ the default sequence discussed previously; $2)$ the one obtained from the first by swapping Atmos and Accel data; $3)$
the one obtained from the first by moving JUNO to the last step; and $4)$ the sequence obtained from the third
by swapping Atmos and Accel data. In any case, Accel data are split into ACdis and ACapp.

The results in Table~\ref{tab:sequences} highlight the different contributions to the current global indication
for NO ($N_\sigma^\alpha=3.9$). This indication is almost saturated by the combination SolRea+JUNO+Atmos ($N_\sigma^\alpha=3.7$),
where SolRea+Atmos data already provide a significant result ($N_\sigma^\alpha=3.0$). Comparatively,  SolRea+JUNO+Accel and
SolRea+Accel reach smaller significance ($N_\sigma^\alpha=2.0$ and $1.0$, respectively). Moreover, within Accel data, 
the addition of ACapp to ACdis does not improve (and in some cases weakens) the significance $N_\sigma^\alpha$, reflecting
the so-called tension between T2K and NOvA in appearance data (see, e.g., \cite{Capozzi:2021fjo}).
These results show that Accel data, in comparison with Atmos data, at present have a lower intrinsic sensitivity to mass ordering, and a weaker synergy
in a fit with JUNO. Conversely, the appreciable Atmos data sensitivity to $\alpha=\pm 1$ 
is further
boosted in combination with JUNO. 
These findings are consistent with recent approaches to Atmos and Accel data analyses
\cite{Eller:2026urd,Jin:2026ejo,Machado:2026shm}.

\newpage
\phantom{.}

The global results discussed in this Section will be analyzed in detail in the following two Sections. 
We shall deconstruct global results into separate indications and large datasets \textcolor{black}{into} smaller ones,
 so as to reconstruct and understand the origin of the observed fit features. 

\section{Analysis of solar and reactor constraints in the light of JUNO}
\label{Sec:Sola}

In this Section we deconstruct the constraints 
shown in the two upper rows of panels in Fig.~\ref{Fig_01}, placed by data from solar and reactor 
(LBrea, SBrea, JUNO) oscillation data.

\newpage
\phantom{.}

\begin{figure}[t]
\begin{minipage}[c]{\textwidth}
\includegraphics[width=0.72\textwidth,
keepaspectratio]{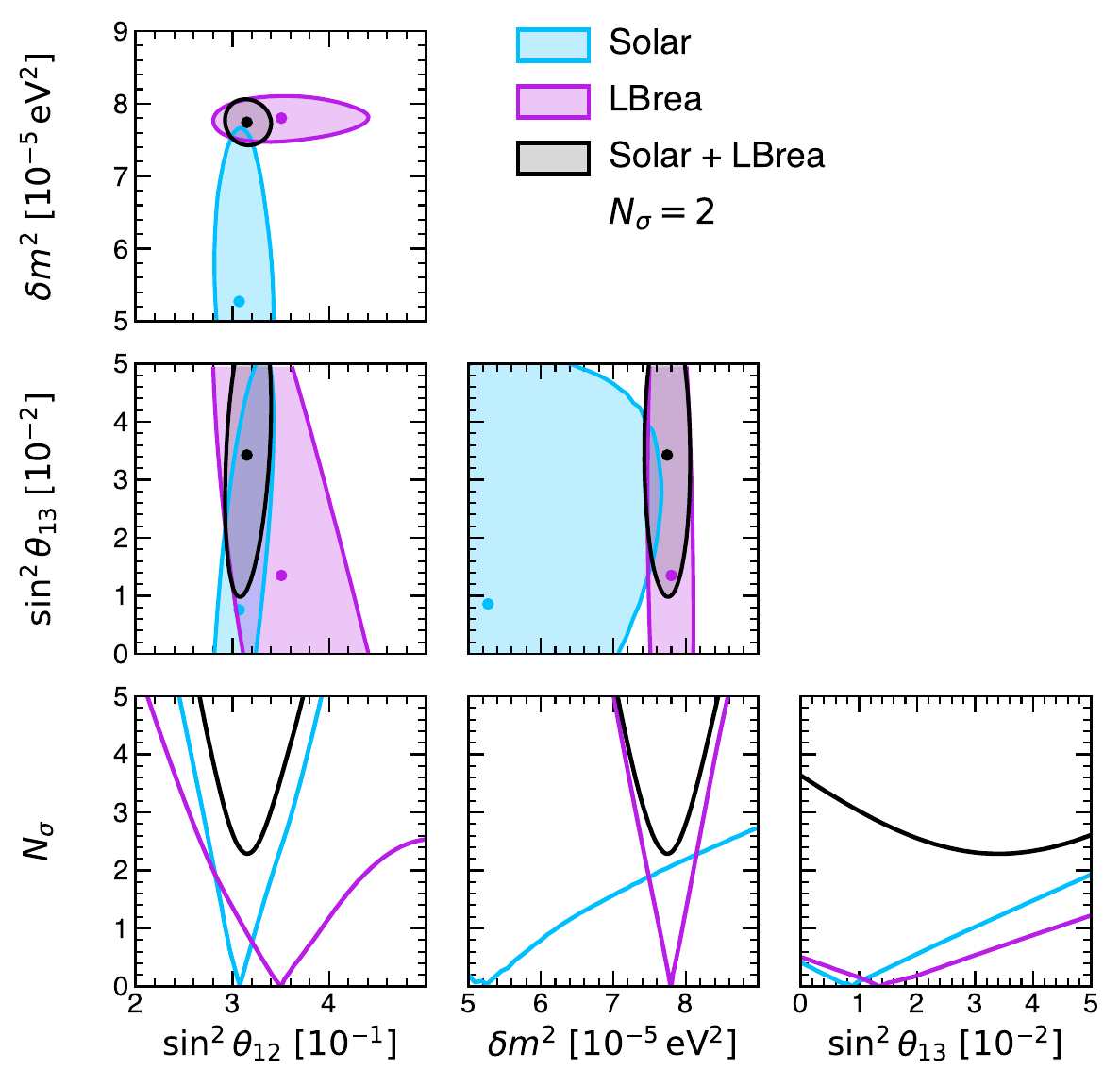}
\vspace*{-3mm}
\caption{\label{Fig_04}
\footnotesize Constraints obtained from solar and long-baseline reactor (LBrea) oscillation searches, both separately and in combination.
The shaded regions are allowed at $N_\sigma = 2$ around the best fit, for each pair of parameters among
$(\sin^2\theta_{12},\,\delta m^2,\,\sin^2\theta_{13})$. The bottom panels show the
$N_\sigma$ projections on each parameter. These results do not depend on the mass ordering.
} 
\end{minipage}
\end{figure}

Figure~\ref{Fig_04} shows the regions allowed at $2\sigma$ by Solar and LBrea data,
both separately and in combination; the regions do not depend on mass ordering. The recent data from SNO+ and SKrea  
strengthen a long-standing tension between LBrea and Solar data: the latter prefer significantly lower \textcolor{black}{values} of 
$\delta m^2$ (and, to some extent, of $\theta_{12}$) than the former, as evident in the top panel.
In the middle panels, both the Solar and the LBrea best fits lie around $\sin^2\theta_{13}\sim 1\times 10^{-2}$.
However, due to different correlations, the corresponding allowed regions overlap more at higher $\theta_{13}$, leading to a combined best-fit value
$\sin^2\theta_{13}\simeq 3.4\times 10^{-2}$ (in the ballpark of SBrea data, within large errors).
In the bottom panels, the Solar+LBrea combination leads
to an offset by $N_\sigma\simeq 2.3$, that measures the overall tension between the two datasets. The JUNO
data add a new twist to this tension, as discussed later.

\medskip
\medskip

\phantom{.}

\begin{figure}[h!]
\begin{minipage}[c]{\textwidth}
\includegraphics[width=.9\textwidth,
keepaspectratio]{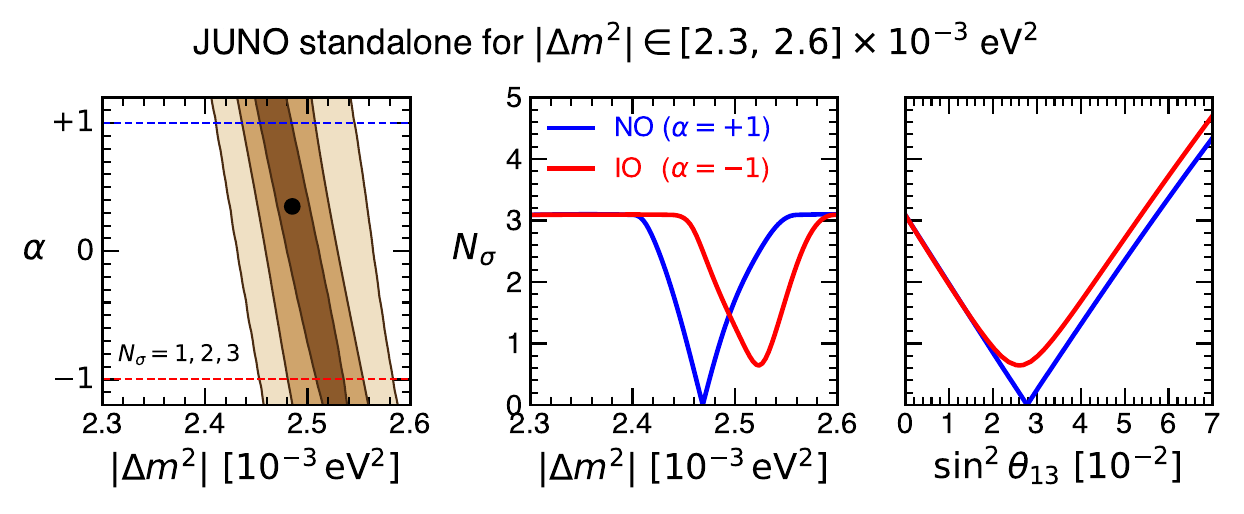}
\vspace*{-3mm} 
\caption{\label{Fig_05}
\footnotesize Analysis of JUNO ``standalone'' data with no external information, apart from restricting the fit range 
$|\Delta m^2| \in [2.3,\,2.6] \times 10^{-3}$~eV$^2$. Left panel:
Joint constraints at $N_\sigma = 1,$ 2, 3  in the plane charted by $|\Delta m^2|$ and $\alpha$, where the latter is formally taken as free continuous parameter. 
The physical cases $\alpha=\pm 1$, marked by horizontal dashed lines, are allowed within $<1\sigma$.
Middle and right panels: JUNO constraints projected onto $|\Delta m^2|$ and $\sin^2\theta_{13}$ for $\alpha=\pm1$.
} \end{minipage}
\end{figure}

\begin{figure}[t]
\begin{minipage}[c]{\textwidth}
\includegraphics[width=.92\textwidth,
keepaspectratio]{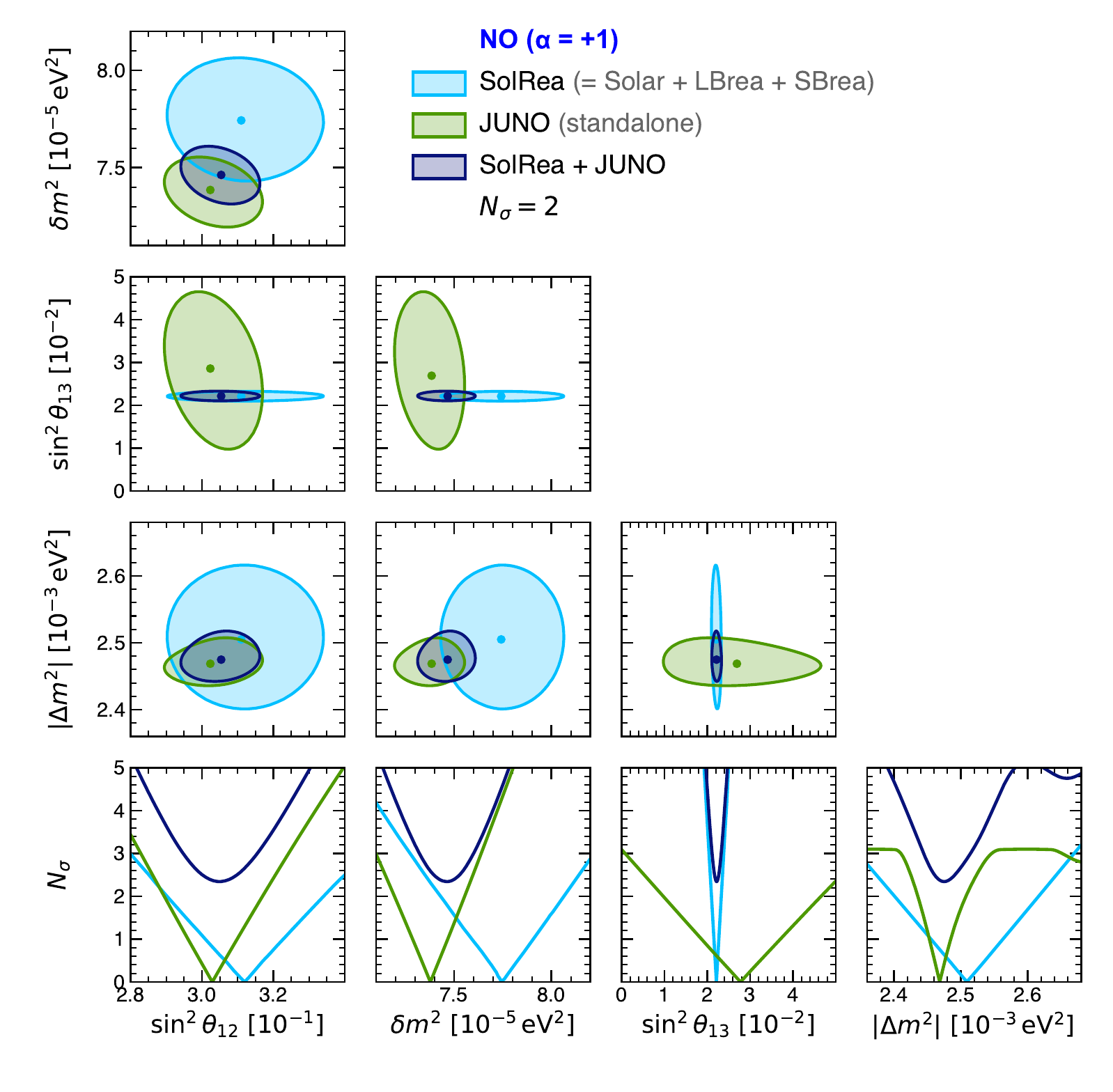}
\vspace*{-6mm}
\caption{\label{Fig_06}
\footnotesize Constraints obtained in NO from the SolRea (=~Solar+LBrea+SBrea) and JUNO (standalone) datasets, both separately and in combination.
The shaded regions are allowed at $N_\sigma = 2$ around the best fit, for each pair of parameters among
$(\sin^2\theta_{12},\,\delta m^2,\,\sin^2\theta_{13},\,|\Delta m^2|)$. The bottom panels show the $N_\sigma$ constraints on each parameter.
} \end{minipage}
\end{figure}

Figure~\ref{Fig_05} shows the analysis of JUNO ``standalone'' data, as taken from 
\cite{JUNO:2026tap} without adding external information. We focus
on $|\Delta m^2|$ values in the phenomenologically relevant range $[2.3,\,2.6] \times 10^{-3}$~eV$^2$, that
excludes all minima---but one---in the quasi-periodic $\chi^2(\Delta m^2)$ profiles.%
\footnote{We recover with good accuracy the published $\chi^2(\Delta m^2)$ profiles for $\alpha=\pm1$ in JUNO 
\protect\cite{JUNO:2026tap} (not shown) by assuming the same external constraint on 
$\theta_{13}$. In general, we take $\theta_{13}$ free.}
 The left plot shows the JUNO fit results in the plane $(|\Delta m^2|,\,\alpha)$ for marginalized $(\delta m^2,\,\theta_{12})$. In JUNO,
the parameter $\alpha$ appears only in the combination $\alpha\varphi$ of Eq.~(\ref{Dm2eediff}) and can be formally taken as continuous 
\cite{Capozzi:2013psa}. 
The preferred value $\alpha=+0.35$ is in the right ballpark and slightly favors NO ($\alpha=+1$); however, since both physical values $\alpha=\pm1$ are allowed at $<1\sigma$, this information is not statistically significant yet. However,
in less than one decade of data taking, 
one expects the best fit of $\alpha$ to get closer \textcolor{black}{to} the true physical value, and to reject the other one at $>3\sigma$ 
\cite{JUNO:2024jaw}.
The middle and \textcolor{black}{right} panels of Fig.~\ref{Fig_05}
show the bounds  on $|\Delta m^2|$ and $\sin^2\theta_{13}$, respectively, for $\alpha=\pm1$. The best fit is reached for NO, while IO is slightly
disfavored at the $N_\sigma^\alpha=0.6$ level. The distance between the $|\Delta m^2|$ best fits in NO and IO agrees with the estimate in Eq.~(\ref{Dm2JUNO}). 
The constraints on $|\Delta m^2|$ are capped at $N_\sigma=3.1$, where the fit hits the (null) lower bound of
$\sin^2\theta_{13}$. The best-fit value of $\sin^2\theta_{13}$ at  $2.8\times 10^{-2}$ agrees with SBrea data. 
Thus, current JUNO data---by themselves---observe $\theta_{13}>0$ (and $\Delta m^2$-driven oscillations) with a significance of $3.1\sigma$.
It is reassuring that Solar, LBrea and JUNO data agree with each other and with SBrea data on $\theta_{13}$, within current uncertainties;
let us now discuss the interplay among these datasets also on other parameters.

\phantom{.}
\begin{figure}[t!]
\begin{minipage}[c]{\textwidth}
\includegraphics[width=.92\textwidth,
keepaspectratio]{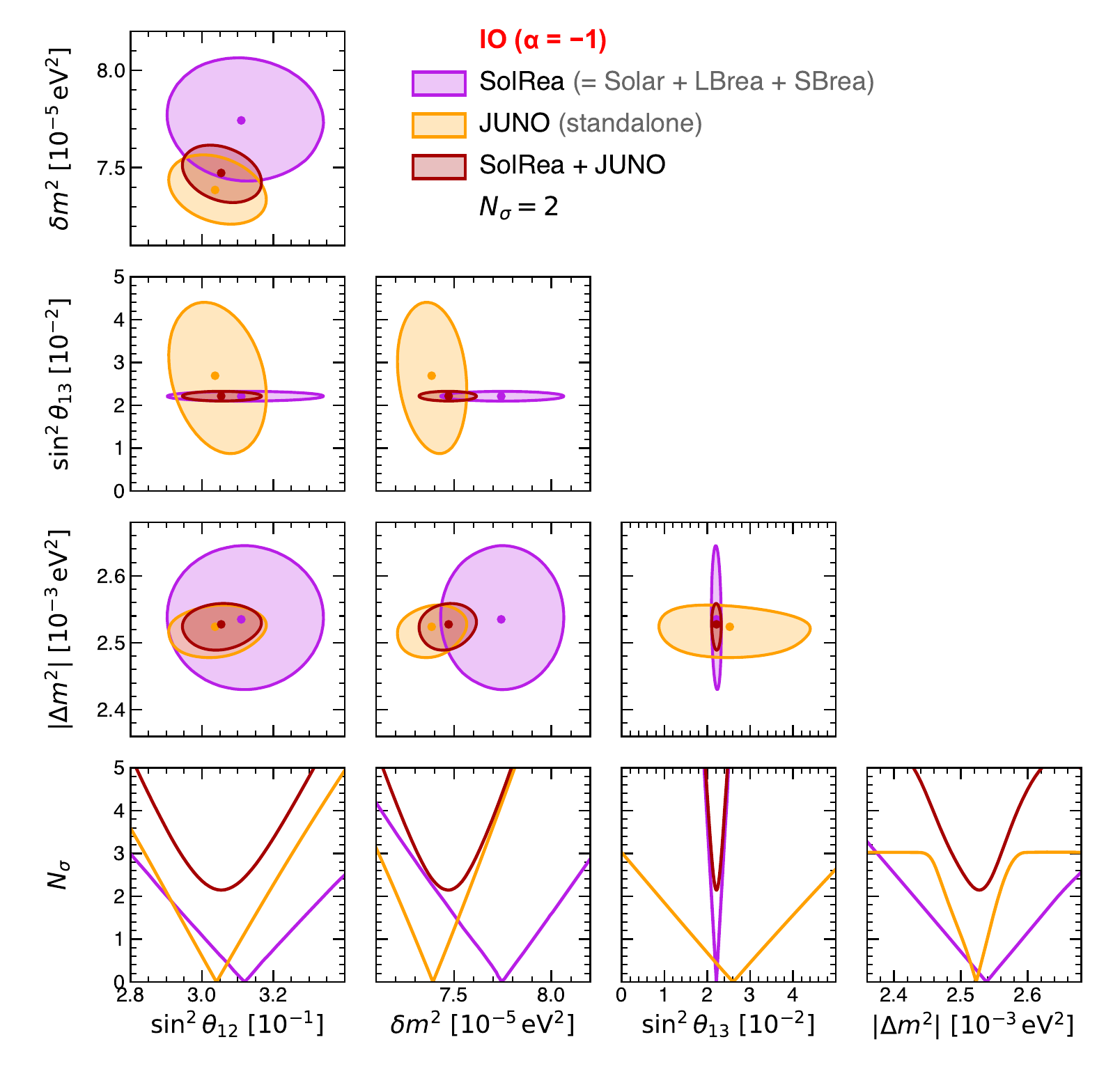} 
\vspace*{-6mm}
\caption{\label{Fig_07}
\footnotesize As in Fig.~\textcolor{black}{\ref{Fig_06}}, but for IO.  In the bottom panels, the
$N_\sigma$ curves for the SolRea+JUNO combination are slightly deeper in IO (this figure) than in NO (Fig.~\ref{Fig_06}), 
consistently with the second row of panels in Fig.~\ref{Fig_01}. 
} \end{minipage}
\end{figure}

Figure~\ref{Fig_06} shows the regions allowed at $2\sigma$ by SolRea and JUNO data,
both separately and in combination, for the case of NO. There is good overall agreement on $\theta_{13}$ (as noted), as well as
on $\theta_{12}$ and $|\Delta m^2|$. Concerning $\delta m^2$, the SolRea best fit (basically determined by the Solar+LBrea combination in Fig.~\ref{Fig_04})
is noticeably higher than the JUNO best fit. As a result, the combination SolRea+JUNO 
leads to an offset by $N_\sigma\simeq 2.3$, that measures the overall tension between the two datasets, mainly due to $\delta m^2$.
This offset is comparable to (but independent \textcolor{black}{of}) the offset in Fig.~\ref{Fig_04}; the two offsets signal an overall tension among
the $\delta m^2$ constraints placed by Solar, LBrea and JUNO data, at a level definitely $>2\sigma$. This tension
is present also in IO (see below) and might signal statistical fluctuations or 
unknown systematics in one or more (classes of) experiments probing $\delta m^2$. 
In this context, the relatively large values of $\delta m^2$ (and of $\theta_{12}$) preferred by the
recent LBrea experiments SNO+ \cite{SNO:2025chx} and SKrea \cite{Super-Kamiokande:2026rrv} need further attention.

Figure~\ref{Fig_07} is analogous to Fig.~\ref{Fig_06}, but for IO. The various constraints on the $(\delta m^2,\,\theta_{12},\,\theta_{13})$ parameters
are only slightly altered, and the overall tension on $\delta m^2$ persists. However, the best-fit values of $|\Delta m^2|$ in the SolRea and JUNO 
datasets are more consistent in IO than in NO, leading to a small relative decrease of the SolRea+JUNO offset ($N_\sigma=2.1$ 
in the lower panels). In other words, the different shifts of $|\Delta m^2|$ in SBrea [Eq.~(\ref{Dm2diff2})] and in JUNO
[Eq.~(\ref{Dm2JUNO})] happen to be slightly more consistent in IO than in NO with current data. This fact explains the 
slight preference for IO vs NO ($\textcolor{black}{N^\alpha_\sigma} = -0.7$) for the SolRea+JUNO combination in Fig.~\ref{Fig_01} and in Table~\textcolor{black}{\ref{tab:sequences}}.   

We conclude this Section with general remarks on the $\delta m^2$ and $|\Delta m^2|$ parameters that govern the oscillation frequencies.
As argued in \cite{Capozzi:2025ovi}, since JUNO is the only experiment measuring both of them, it is useful to compare it with
all the other experiments combined, namely, ALL$-$JUNO (=~SolRea+Accel+Atmos).

\begin{figure}[t]
\begin{minipage}[c]{\textwidth}
\includegraphics[width=\textwidth,
keepaspectratio]{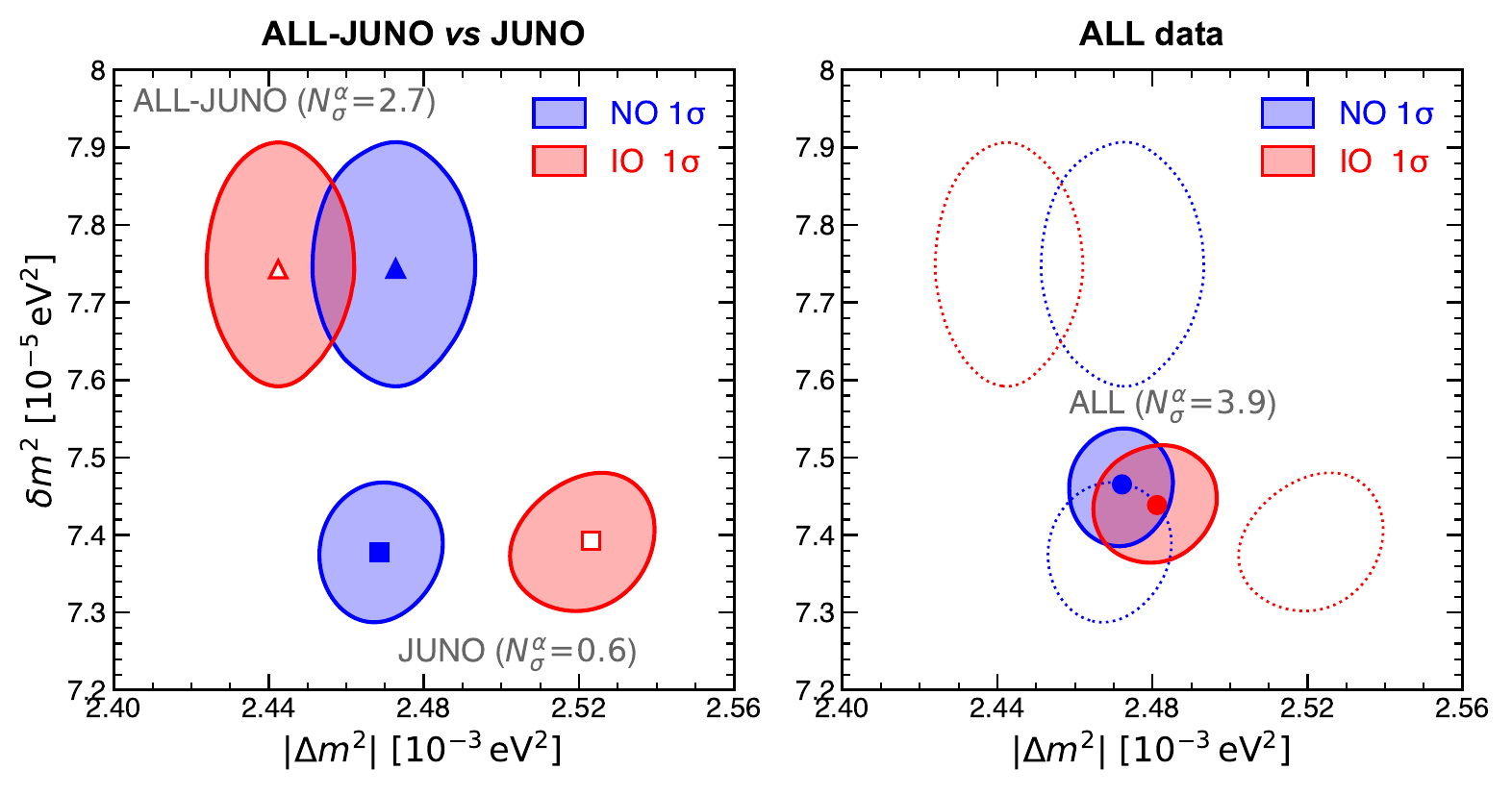}
\vspace*{-4mm} 
\caption{\label{Fig_08}
\footnotesize Joint constraints on the parameters ($\delta m^2,\,|\Delta m^2|$), with and without JUNO. 
Left panel: $1\sigma$ regions allowed by JUNO standalone data, versus $1\sigma$ regions 
allowed by rest-of-the-world data (ALL$-$JUNO), for both NO (blue shades) and IO (red shades). 
The corresponding  $N^\alpha_\sigma$ offset of IO relative to NO is also indicated. 
Right panel: $1\sigma$ regions allowed by all data (ALL) for NO and IO, corresponding to 
the  ($\delta m^2,\,|\Delta m^2|$) covariances at $1\sigma$ in Figs.~\ref{Fig_02} and \ref{Fig_03}, respectively.   
} \end{minipage}
\end{figure}

Figure~\ref{Fig_08} shows the $1\sigma$ constraints placed by JUNO and ALL$-$JUNO data on $(\delta m^2,\,|\Delta m^2|)$, both separately (left panel) and
in combination (right panel)  for the NO (blue) and IO (red) cases.  
In the left panel, the $|\Delta m^2|$ best fits for ALL$-$JUNO are displaced by a shift in rough agreement with 
Eq.~(\ref{Dm2A}), that holds for the dominant Accel+Atmos data (SBrea data being 
less constraining on $|\Delta m^2|$). By itself, the ALL$-$JUNO dataset disfavors IO by $\textcolor{black}{N^\alpha_\sigma}=2.7$ $(\Delta\chi^2_A=\textcolor{black}{7.4})$.
The $|\Delta m^2|$ best fits for JUNO are separated by a shift that is opposite---and 
larger in size---with respect to ALL$-$JUNO, in good agreement with Eq.~(\ref{Dm2JUNO}).
By itself, JUNO slightly favors NO by $\textcolor{black}{N^\alpha_\sigma}=0.6$ $(\Delta\chi^2_B=0.4)$, as previously shown. 
Since the JUNO and ALL$-$JUNO data are well aligned in $|\Delta m^2|$ in NO, but not in IO, one expects 
that the combination of ALL data can disfavor IO by $\Delta \chi^2_{A+B}>\Delta\chi^2_A+\Delta\chi^2_B$.  

The right panel of Fig.~\ref{Fig_08} shows the $1\sigma$ constraints placed by ALL data in combination (to be compared with the separate ALL$-$JUNO and JUNO
boundaries, shown as dotted lines). The case of IO is disfavored by $N_\sigma^\alpha=3.9$, corresponding to $\Delta\chi^2_{A+B}=\textcolor{black}{15.3}$, a factor of two 
larger than $\Delta\chi^2_A+\Delta\chi^2_B=\textcolor{black}{7.8}$. Thus the two datasets prefer NO by themselves, and even more so in combination.  
This fact represents a robust indication against IO, which is unlikely to be overturned. However, its
current significance depends sensitively 
on possible systematic uncertainties, that may shift the best-fit values of $\Delta m^2$  in different (classes of) experiments. For instance, 
the ALL$-$JUNO determination of $|\Delta m^2|$ is significantly affected by experiments based on neutrino interactions in  (liquid or solid) water; 
within current interaction models \cite{Furmanski:2026arq}, possible percent-level biases
on $E$-reconstruction for $O(\mathrm{GeV})$ events in water  might
systematically affect $\Delta m^2$ via $\Delta m^2/E$ in all such experiments. 
Concerning JUNO, one should notice that, within current statistics, $\Delta m^2$ oscillations are not yet resolved 
into a few clearly separated peaks. In general,
one cannot exclude that future improvements (e.g., higher statistics in JUNO or better interaction models
for ALL$-$JUNO data) may appreciably shift the current $|\Delta m^2|$ best fits either way, altering the current 
indications for NO.  

In Fig.~\ref{Fig_08}, the vertical displacement of the $\delta m^2$ best-fit values between JUNO and ALL$-$JUNO data 
is a sobering reminder
of the above issues. Such displacement, being largely independent \textcolor{black}{of} the mass ordering, is suggestive of 
statistical or systematic fluctuations at the $\sim 2\sigma$ level. 
If an unlucky fluctuation of similar size displaces also the JUNO or ALL$-$JUNO best-fit values of $|\Delta m^2|$,
the  preference for NO can be significantly weakened (or strengthened), although presumably not overturned in favor of IO. 

Finally, the left panel of Fig.~\ref{Fig_08} 
shows that the JUNO measurements of the two squared mass \textcolor{black}{differences} already dominate with respect to ALL$-$JUNO data.
However, the latter still have a significant effect in the global combination (ALL data, right panel), where the best fit points 
do not coincide with the JUNO ones by $\sim 1\sigma$ in NO and by $\sim 2\sigma$ in IO (in units of JUNO uncertainties). 
Also notice that the small 
difference between the $\delta m^2$ best-fit values in NO and IO changes sign from JUNO to ALL data;
this is not the case for $|\Delta m^2|$, whose best-fit value in NO remains smaller than in IO
when passing from JUNO to ALL data. 
These results show how leading constraints may be affected by subleading ones in global fits for NO and IO.

\vspace{0mm}
\section{Analysis of accelerator and atmospheric constraints in the light of JUNO}
\label{Sec:Acce}
\vspace{0mm}

In this Section we compare JUNO to  Accel and Atmos data. The latter ones bring further sensitivity to 
mass ordering $\alpha$ (both intrinsically and through the $|\Delta m^2|$ synergy with JUNO), as well as 
peculiar sensitivities to $(\theta_{23},\,\delta)$. 
Since both \textcolor{black}{Accel} and Atmos datasets need an input for $(\delta m^2,\,\theta_{12})$, and also
benefit from an accurate $\theta_{13}$ input, it is understood that they are always combined with SolRea data. 
For the sake of simplicity,
we limit our discussion to the $(|\Delta m^2|,\sin^2\theta_{23},\,\delta)$ parameters for $\alpha=\pm1$
and do not split Accel data into ACdis+ACapp.

\begin{figure}[t]
\begin{minipage}[t]{0.495\textwidth}
\includegraphics[width=\textwidth,height=0.8\textheight,keepaspectratio]{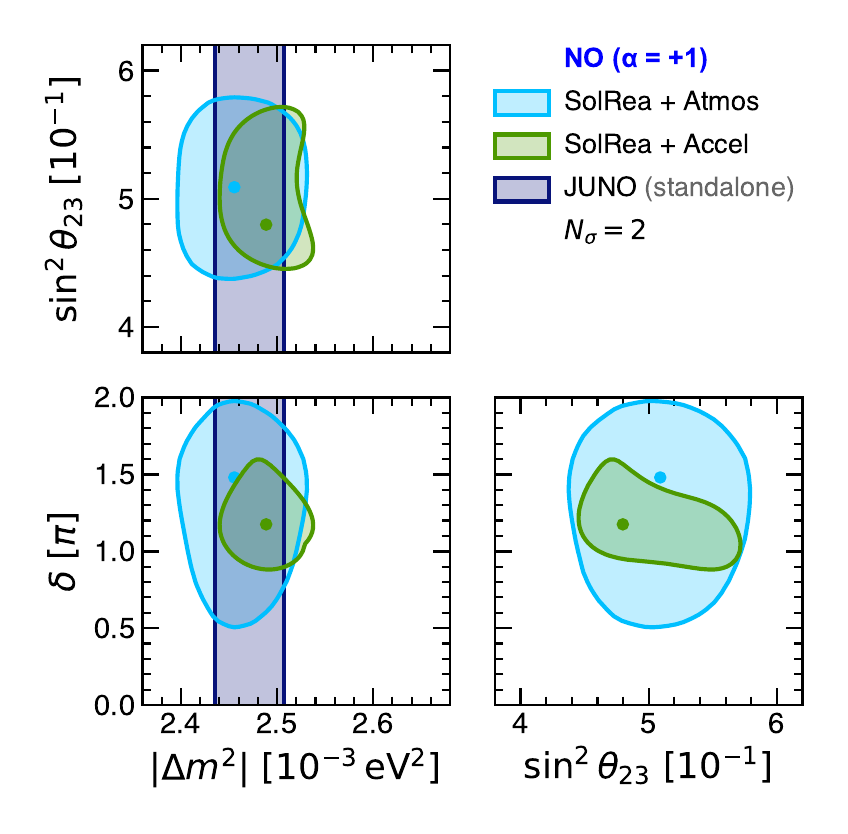}
\vspace*{-6mm}
\caption{\label{Fig_09}
\footnotesize JUNO vs Atmos and Accel results: 
Constraints obtained in NO from the SolRea+Atmos, SolRea+Accel, and JUNO (standalone) datasets, considered separately.
The shaded regions are allowed at $2\sigma$ for each pair of parameters among
$(|\Delta m^2|,\,\sin^2\theta_{23},\,\delta)$. 
} \end{minipage}
\hfil
\begin{minipage}[t]{0.495\textwidth}
\includegraphics[width=\textwidth,height=0.8\textheight,keepaspectratio]{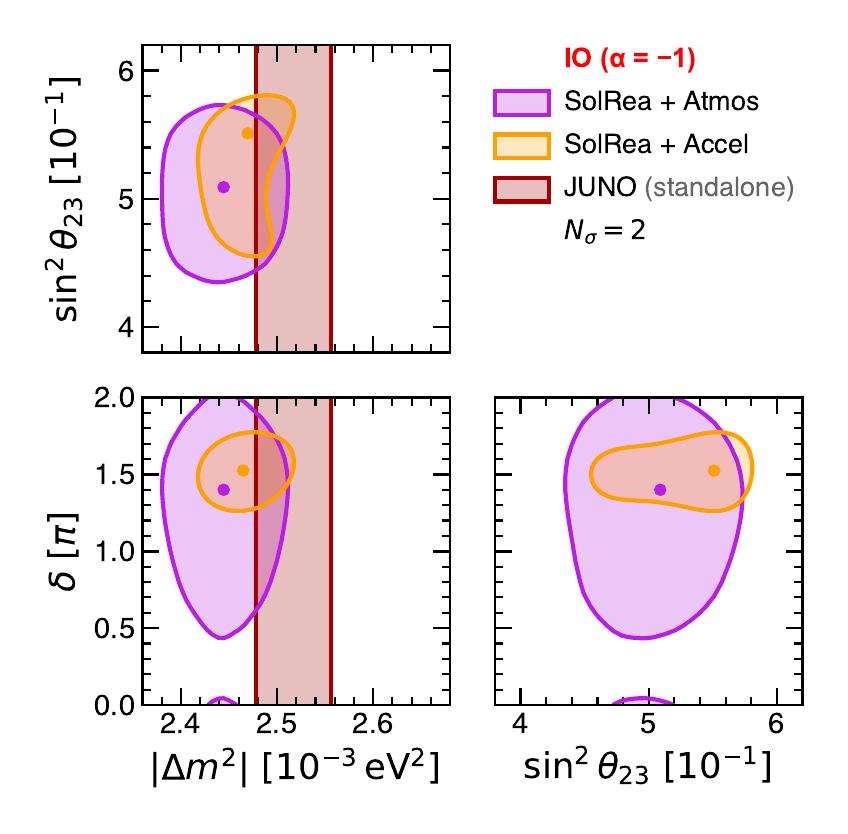}
\vspace*{-6mm} 
\caption{\label{Fig_10}
\footnotesize  As in Fig.~\ref{Fig_09}, but for IO.  
} \end{minipage}
\end{figure}

Figures~\ref{Fig_09} and \ref{Fig_10} show the $2\sigma$ regions separately allowed by atmospheric, accelerator \textcolor{black}{and} JUNO data
in the three planes charted by any pair of parameters among $(|\Delta m^2|,\sin^2\theta_{23},\,\delta)$, for NO and IO, respectively.
In such figures, the left panels show how the $|\Delta m^2|$ constraints are displaced from NO to IO in JUNO
[Eq.~(\ref{Dm2JUNO})] and in Accel or Atmos data [Eq.~(\ref{Dm2A})]. It appears that the relative displacements with JUNO grow
from NO to IO for both Accel and Atmos data, and especially for the latter.
The right panel in \textcolor{black}{Figs.}~\ref{Fig_09} and \ref{Fig_10} allows 
to compare the Accel and Atmos constraints on $(\sin^2\theta_{23},\,\delta)$. It appears that
the Atmos constraints remain stable from NO to IO, while the Accel ones 
change significantly, with a better overall consistency reached in IO. In particular, for 
IO, both Accel and Atmos data prefer $\delta\simeq 3\pi/2$ and $\theta_{23}>\pi/4$. 
Note also that, within Accel data, ACapp are more sensitive than ACdis to $\delta$ and to the octant of $\theta_{23}$.

We have thus reconstructed some of the findings discussed in Section~\ref{Sec:Glob} and after Table~\ref{tab:sequences} 
about the NO preference, namely: 
$(i)$ JUNO is currently synergic with both Accel and Atmos data, and especially with the latter; $(ii)$ if added on top 
of Atmos data, the Accel data improve the synergy on $|\Delta m^2|$, but degrade the agreement 
on $\delta$ and $\theta_{23}$ octant, with the two effects roughly canceling in $N_\sigma^\alpha$;
$(iii)$ within the Accel dataset, the synergy effect is mainly due to ACdis (more sensitive to $|\Delta m^2|$) while
an opposite effect occurs due to \textcolor{black}{ACapp} (more sensitive to $\delta$ and the $\theta_{23}$ octant).

It is worthwhile to further deconstruct these effects in terms of single experiments,
to highlight individual (and not necessarily converging) contributions to the overall NO preference.
We focus on the dominant experiments among the Atmos ones (SKatm and IC) and 
Accel ones (T2K and NOvA).

\begin{figure}[t]
\begin{minipage}[t]{0.495\textwidth}
\includegraphics[width=\textwidth,height=0.8\textheight,keepaspectratio]{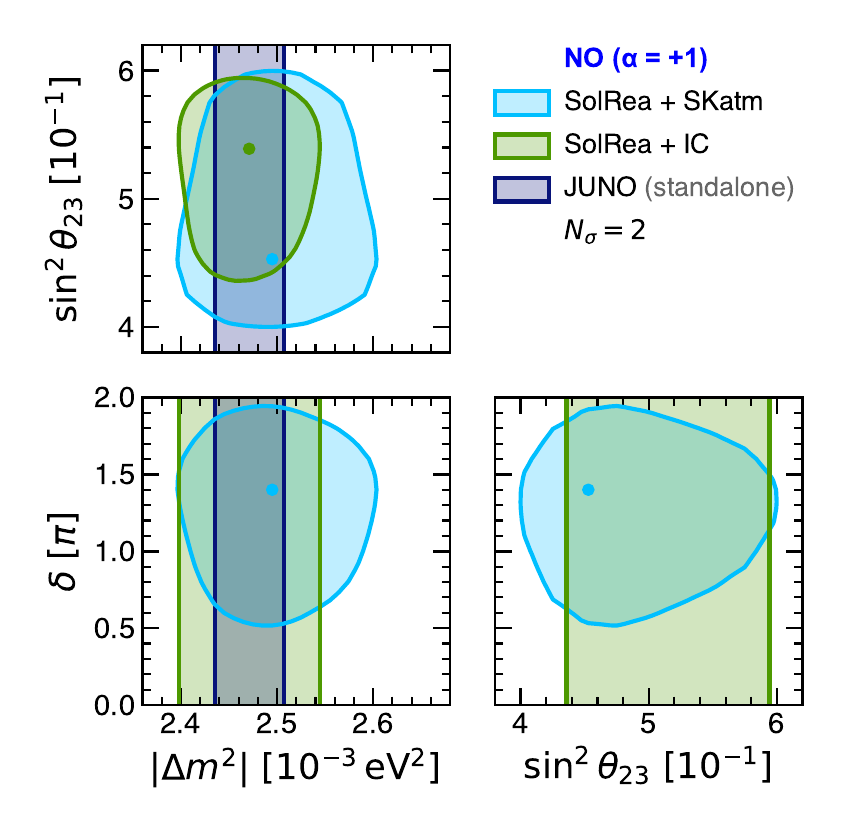}
\vspace*{-6mm}  
\caption{\label{Fig_11}
\footnotesize JUNO vs single atmospheric experiments: 
Constraints obtained in NO from the SolRea+SKatm, SolRea+IC, and JUNO (standalone) datasets, considered separately.
The shaded regions are allowed at $2\sigma$ for each pair of parameters among
$(|\Delta m^2|,\,\sin^2\theta_{23},\,\delta)$. 
} \end{minipage}
\hfil
\begin{minipage}[t]{0.495\textwidth}
\includegraphics[width=\textwidth,height=0.8\textheight,keepaspectratio]{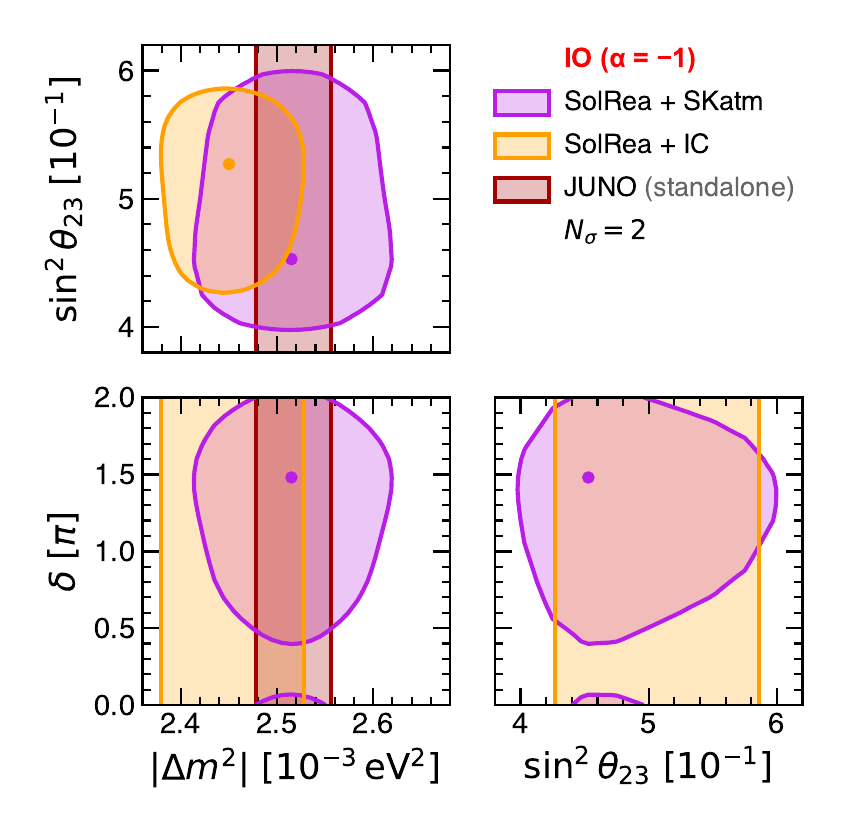}
\vspace*{-6mm}
\caption{\label{Fig_12}
\footnotesize   As in Fig.~\ref{Fig_11}, but for IO. 
} \end{minipage}
\end{figure}

\begin{figure}[t]
\begin{minipage}[t]{0.49\textwidth}
\includegraphics[width=\textwidth,height=0.8\textheight,keepaspectratio]{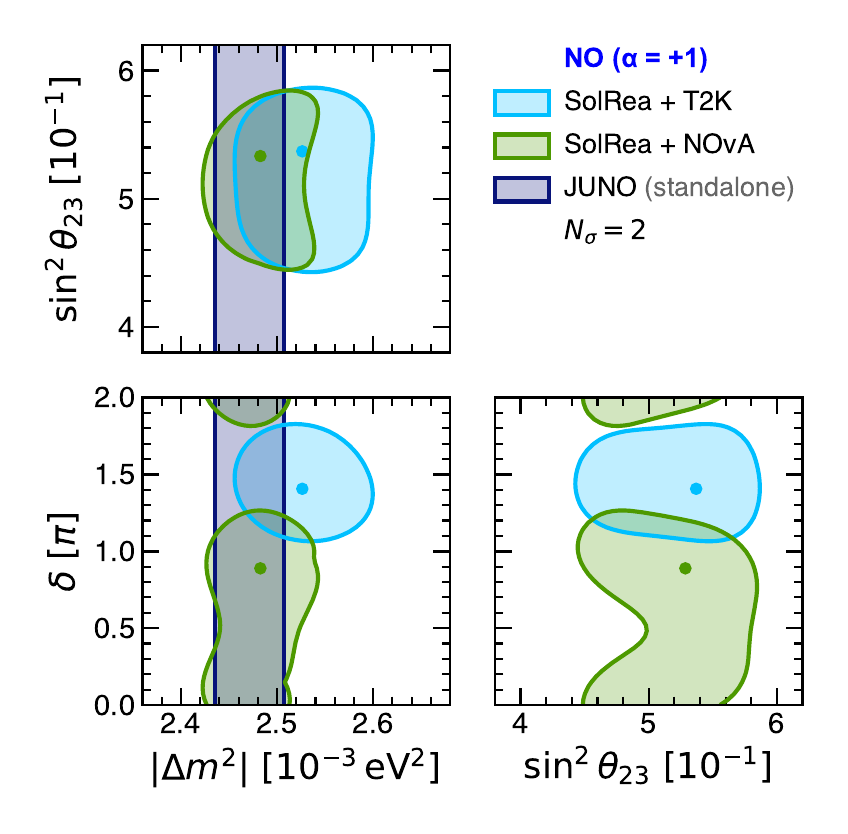}
\vspace*{-6mm}
\caption{\label{Fig_13}
\footnotesize JUNO vs single accelerator experiments:
Constraints obtained in NO from the SolRea+T2K, SolRea+NOvA, and JUNO (standalone) datasets, considered separately.
The shaded regions are allowed at $N_\sigma = 2$ for each pair of parameters among
$(|\Delta m^2|,\,\sin^2\theta_{23},\,\delta)$. 
} 
\end{minipage}
\hfil
\begin{minipage}[t]{0.49\textwidth}
\includegraphics[width=\textwidth,height=0.8\textheight,keepaspectratio]{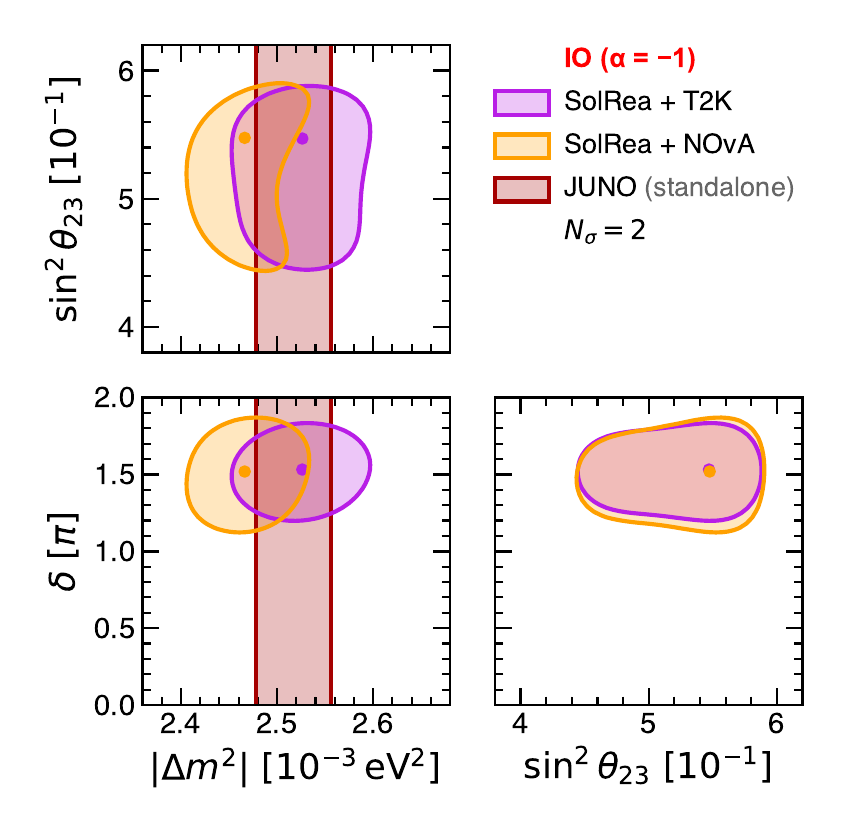}
\vspace*{-6mm} 
\caption{\label{Fig_14}
\footnotesize As in Fig.~\textcolor{black}{\ref{Fig_13}}, but for IO.  
} 
\end{minipage}
\end{figure}

Figures~\ref{Fig_11} and \ref{Fig_12} are analogous to Figures~\ref{Fig_09} and \ref{Fig_10},
but refer to the separate experiments SKatm and IC. 
\textcolor{black}{Figures}~\ref{Fig_13} and \ref{Fig_14} refer, similarly, to the separate Accel experiments T2K and NOvA. 
It is understood that they are always combined with SolRea data, that provide the needed input
for $(\delta m^2,\,\theta_{12})$ and for $\theta_{13}$. 

Concerning $|\Delta m^2|$, all the best fits are shifted from NO to IO, leading to various (mis)alignments.
It turns out that IC and NOvA are more aligned 
with JUNO in NO. Conversely, T2K and (to a lesser extent) SKatm are more aligned 
with JUNO in IO; see also \cite{Machado:2026shm}. 
The results in Figs.~\ref{Fig_11}\textcolor{black}{--}\textcolor{black}{\ref{Fig_14}} show that, at present, it is dangerous to rely upon the $|\Delta m^2|$ synergy
of a single \textcolor{black}{Accel or Atmos experiment} with JUNO. Combinations of two or more
datasets among Accel or Atmos, as in Figs.~\ref{Fig_09} and \ref{Fig_10},
are expected to provide more stable results against single experiments. 

We emphasize that the $|\Delta m^2|$ (mis)alignment is not the only \textcolor{black}{diagnostic} relevant for mass ordering. 
The consistency among the other parameters (especially the unknown ones) at best fit should also be checked.
 
In particular, regarding the constraints on $\delta$,  Figs.~\ref{Fig_11}\textcolor{black}{--}\textcolor{black}{\ref{Fig_14}} show \textcolor{black}{that}
T2K and SKatm provide mutually consistent indications for
$\delta\sim 3\pi/2$  (i.e., nearly maximal CP violation) in both IO and NO. Furthermore, in IO, also
the NOvA data favor $\delta\sim 3\pi/2$, in which case the CP phase $\delta$ would
be already ``measured'' by the combination of T2K+NOvA+SKatm data. However, in the NO case, NOvA favors
CP conservation at $\delta\sim \pi$, diluting the previous indications for large CP violation, and weakening the overall
NO preference. These inconsistencies stem from the tension between NOvA and T2K(+SKatm), and produce
the null or slightly negative contribution of ACapp data to $N_\sigma^\alpha$ already noted in Table~\ref{tab:sequences}.
Since ACapp data are still statistically limited, these issues might just be related to unlucky fluctuations.  

Finally, concerning the two quasi-degenerate octants of $\theta_{23}$, only
SKatm data favor the lower one, while IC, T2K and NOvA favor the upper one, in both NO and IO; 
the overall balance is unstable and cannot be guessed at \textcolor{black}{a} glance, 
as the octant degeneracy \cite{Fogli:1996pv} is notoriously fragile and is entangled
with both mass ordering and CP-violation effects, as discussed in a vast literature 
(see, e.g., \cite{Barger:2001yr,Sugama:2023sjf,Goswami:2025wla} and references therein). 
As discussed in Sec.~\ref{Sec:Glob}, our global fit turns out 
to slightly favor $\theta_{23}<\pi/4$ in NO, and $\theta_{23}>\pi/4$ in IO.
However, these indications remain fragile and can be flipped at $\lesssim 1\sigma$ for NO and $\gtrsim 1\sigma$ for IO,
as shown in \textcolor{black}{Figs.}~\ref{Fig_02} and \ref{Fig_03}. 

\vspace{0mm}
\section{Summary and discussion}
\label{Sec:Summ}
\vspace{0mm}

We have updated our previous global $3\nu$ oscillation data analysis
\cite{Capozzi:2025wyn,Capozzi:2025ovi} with the recent and well-documented results from 
JUNO \cite{JUNO:2026tap,JUNOanc}, SNO+ \cite{SNO:2025chx,SNOanc}, SK reactor \cite{Super-Kamiokande:2026rrv}, 
T2K \cite{T2K2026,T2K:2026fmj}, NOvA \cite{NOvA2026}, and KM3/ORCA-6 \cite{KM3NeT:2024ecf,KM3anc}. 
In the light of the current focus on JUNO results and on mass-ordering, 
we have changed our previous methodology in constructing 
progressive combinations of datasets from oscillation searches in
Solar, long-baseline reactor (LBrea), short-baseline reactor (SBrea), medium-baseline reactor
(\textcolor{black}{MBrea}~=~JUNO), long-baseline accelerator (Accel) in disappearance and appearance (Accel~=~ACdis+ACapp),
and atmospheric (Atmos) experiments. Our estimates of the statistical significance 
for the IO-NO difference $N_\sigma^\alpha$ (in standard deviations)
start from the largest combination of datasets with $N_\sigma^\alpha=0$, namely, SolRea=Solar+LBrea+SBrea.
We have discussed in detail the evolution of $N_\sigma$ and of the oscillation parameter bounds
in our default fit sequence (see Table~\ref{tab:sensitivity}), as
obtained by progressively adding JUNO, ACdis, ACapp and Atmos data (see Fig.~\ref{Fig_01}).

The global fit results are reported in Table~\ref{tab:globalfit} and in Figs.~\ref{Fig_02}~and~\ref{Fig_03}.
Numerical tables of related $\chi^2$ functions can be found at the website {\tt https://global-nu.org\/}
\cite{globalnu}. We find that:  
all the \textcolor{black}{oscillation} parameters are constrained at $\pm 3\sigma$ level (at least); the squared-mass parameters
$\delta m^2$ and $|\Delta m^2|$ are measured at percent and subpercent level, respectively;
there are  slight hints in favor of CP violation with $\sin\delta<0$ (at $1.4\sigma$) and of the first octant 
of $\theta_{23}$ (at $0.3\sigma$); there is a significant preference for NO, at the level of $3.9\sigma$.

We have also considered alternative paths to reach the same global value $N_\sigma^\alpha=3.9$, 
by permuting the JUNO, Accel and Atmos data in the fit sequences (see Table~\ref{tab:sequences}).
We find that the preference for NO is dominated by the 
combination of atmospheric and JUNO datasets: if JUNO (atmospheric) data are excluded from the fit, the preference is lowered to $2.7\sigma$ ($2.0\sigma$), and to $1.0\sigma$ if both are excluded. 

We have deconstructed these findings by analyzing specific combinations of data, especially (but not only)
to test the alignment 
of different constraints on the $\delta m^2$ and $|\Delta m^2|$ parameters, that JUNO is measuring simultaneously for the first
time. We note that the statistical significance of oscillations driven by $(|\Delta m^2|,\theta_{13})$
reaches $3.1\sigma$ in JUNO standalone data  (see Fig.~\ref{Fig_05}). 

Concerning $\delta m^2$, we find an appreciable tension on this parameter (and, to some extent, on $\theta_{12}$) 
between Solar and LBrea  data (see Fig.~\ref{Fig_04}), and between SolRea and JUNO data (see Figs.~\ref{Fig_06} and 
\ref{Fig_07}), both at $>2\sigma$ level.
These tensions are basically independent \textcolor{black}{of} mass ordering, and might signal some underlying systematics. 
In particular, it will be important to follow the evolution
of future LBrea data from SNO+ and Super-Kamiokande, currently preferring higher values than JUNO for both $\delta m^2$ and 
$\sin^{\textcolor{black}{2}}\theta_{12}$. 

Concerning $|\Delta m^2|$, we have reviewed in some detail
the phenomenology of its different shifts in the $\nu_e\to\nu_e$ and 
$\nu_\mu\to\textcolor{black}{\nu_\mu}$ disappearance channels for $\alpha=\pm1$. 
In Fig.~\ref{Fig_08} we have shown that the $|\Delta m^2|$ estimates in
JUNO and ALL$-$JUNO data are well aligned in NO, but widely separated in IO;
in the same figure, the $\alpha$-independent tension on $\delta m^2$ 
between JUNO and ALL$-$JUNO data is also evident.

We have further deconstructed the global data fit, by comparing JUNO with either atmospheric or accelerator data.
The comparison with JUNO is made in both NO and IO,
first at the level of aggregate datasets 
(Atmos and Accel, Figs.~\ref{Fig_09} and \ref{Fig_10}), and then at the level of single atmospheric experiments
(\textcolor{black}{SKatm} and IC, Figs.~\ref{Fig_11} and \ref{Fig_12}) and accelerator experiments (T2K and NOvA, 
Figs.~\ref{Fig_13} and \ref{Fig_14}). As it can be expected on statistical grounds,
the overall $|\Delta m^2|$ alignment with JUNO in NO is more evident in 
comparison with aggregate datasets (especially \textcolor{black}{Atmos})
than in single experiments, whose relative shifts may prefer IO. We
have also discussed the (mis)alignment of the $\theta_{23}$
and $\delta$ best fits for $\alpha=\pm1$, and their interplay.

For all the above reasons, it seems to us dangerous (now and in the \textcolor{black}{near} future) to 
rely on the $|\Delta m^2|$  alignment between JUNO and one single (accelerator or 
atmospheric) experiment, as the main indicator of the true mass ordering. In our opinion, it is safer
to compare JUNO with (at least) one proper combination of $\geq 2$ experiments in the same
category (Accel or Atmos), where shared systematics are accounted for, and 
statistical fluctuations can be compensated. 
Experimental collaborations should consider \textcolor{black}{merging} their analysis teams
to pursue this common goal. At the same time, further theoretical
investigations are needed in the field of neutrino-nucleus interactions, whose systematics
may bias $|\Delta m^2|$ via energy reconstruction. 
The dispersion of $\delta m^2$ estimates
among JUNO, long-baseline reactor and solar experiments serves as a sobering reminder that $> 2\sigma$
fluctuations can and do occur with real data.

\medskip

\medskip

\medskip

\medskip

\medskip

{\em Note added.\/} When the text of this work was being completed, the global neutrino data analyses in 
\cite{Beccaria:2026uzw,Esteban:2026}  appeared.
Our results on the global fit parameters agree with those in \cite{Beccaria:2026uzw} and 
\cite{Esteban:2026} within a fraction of standard deviation, except for
$\theta_{23}$ in \cite{Beccaria:2026uzw}, where the preferred octant is flipped and the 
statistical difference from our best fit reaches $\sim 1\sigma$.     

\medskip

\acknowledgments

This work was partially supported by the Theoretical Astroparticle
Physics (TAsP) initiative of the Istituto Nazionale di Fisica Nucleare (INFN). 
Preliminary results of our updated global analysis have been shown in various conferences, including the presentations
by F.~Marcone at {\em NOW 2026\/} \cite{NOW2026}, by E.~Lisi at {\em ICFA 2026\/} \cite{ICFA2026}, and by A.~Marrone
at {\em Discrete 2026\/} \cite{Discrete2026}. We thank A.~Palazzo for previous collaboration on global neutrino data analyses. 
E.L. thanks Y.~Cao, G.~Ranucci and Y.~Wang for interesting conversations about JUNO.
\textcolor{black}{A.M.\ thanks M.~Sisti for useful discussions on the JUNO experiment and detector.
}


{}

\end{document}